\documentclass{egpubl}

\JournalSubmission    %
\makeatletter
\copyrightTextTitPag{Preprint.}
\copyrightTextRunPag{Preprint.}
\def\ps@titlepage{\let\@mkboth\@gobbletwo
 \def\@oddhead{}%
 \def\@oddfoot{{\tiny\raisebox{\z@}[8pt][1pt]{\parbox[t]{18pc}{\sloppy\p@copyrightTextTitPag}}}\hfill}%
 \let\@evenhead=\@oddhead \let\@evenfoot=\@oddfoot
 \let\sectionmark=\EmptySectionmark \let\subsectionmark=\EmptySubsectionmark}
\def\p@Wileypagenumber{\thepage\ of \pageref*{PaperLastPage}}
\makeatother
\AtBeginDocument{\hypersetup{pdfsubject={Preprint},
  pdfkeywords={progressive mesh compression, lossless coding, entropy modeling, Transformer}}}

\usepackage[T1]{fontenc}
\usepackage{dfadobe}

\usepackage{cite}  %
\BibtexOrBiblatex

\electronicVersion
\PrintedOrElectronic
\ifpdf \usepackage[pdftex]{graphicx} \pdfcompresslevel=9
\else \usepackage[dvips]{graphicx} \fi

\usepackage{egweblnk}

\usepackage{amsmath}
\usepackage{amssymb}
\usepackage{booktabs}
\usepackage{multirow}
\usepackage{xcolor}
\title[Joint Entropy Modeling for Progressive Lossless Mesh Coding]%
      {Transformer-Based Joint Entropy Modeling for Progressive\\ Lossless Triangle-Mesh Compression}

\author[J. Kim, J. Lee \& T. Park]
{Jieun Kim$^{\ast}$, Jiwon Lee$^{\ast}$ and Taejung Park$^{\dagger}$
 \\ Department of Computer Science, Engineering and Converged Technology, Duksung Women's University, Seoul, Republic of Korea
 \\ {\footnotesize $^{\ast}$Equal contribution. \quad $^{\dagger}$Corresponding author: tjpark@duksung.ac.kr}}

\usepackage{pdfpages}
\begin{document}

\maketitle
\begin{abstract}
Progressive lossless coding lets one bitstream of a triangle mesh be decoded into successively finer levels of detail while recovering the quantized mesh exactly, but the octree coder of Peng and Kuo, a representative geometry-driven progressive coder, is markedly less compact than current single-rate codecs. We trace this gap to its probability model: symbols are coded with hand-designed pseudo-probabilities, and the correlated symbols of an octree cell are treated as independent. We improve this codec while keeping its octree subdivision, and with it bit-identical reconstructions: we replace these pseudo-probabilities with two Transformer predictors whose inputs are computed solely from the vertex-adjacency graph that the decoder rebuilds. A joint entropy model then codes all symbols of a cell together: one distribution over the 255 non-empty child patterns for geometry and an autoregressive model over per-neighbor split symbols for connectivity. On 1,000 test meshes whose vertex coordinates are quantized to 12 bits, i.e., to a grid of $2^{12}$ cells per axis on the bounding cube, our codec reaches a mean per-mesh rate of 9.36 bits per vertex against 22.89 for the original octree codec, both counted without side information, and 9.98 including side information against 17.26 for Draco and 12.96 for AOMedia PMC, and it is smaller than PMC on 82\% of the test meshes. The margin narrows with mesh size: above 20,000 vertices our codec and PMC are on par (9.18 versus 9.11). Because Draco, PMC and our codec losslessly code the same quantized mesh at each bit depth from 6 to 12, their distortions coincide; over these bit depths, our codec needs a median of 28.9\% fewer bits per mesh than PMC and 43.9\% fewer than Draco (Bj{\o}ntegaard delta rate, side information included). Coding the symbols of a cell jointly reduces the total coded size of the test set by 18.0\% relative to the best coding mode that treats them as independent, whereas fine-tuning the independent model for the same number of steps gains less than 1\%. The price is GPU-bound per-node inference, which suits archival and progressive streaming rather than real-time use.

\end{abstract}
\section{Introduction}
\label{sec:intro}

\begin{figure*}[t]
  \centering
  \includegraphics[width=\textwidth]{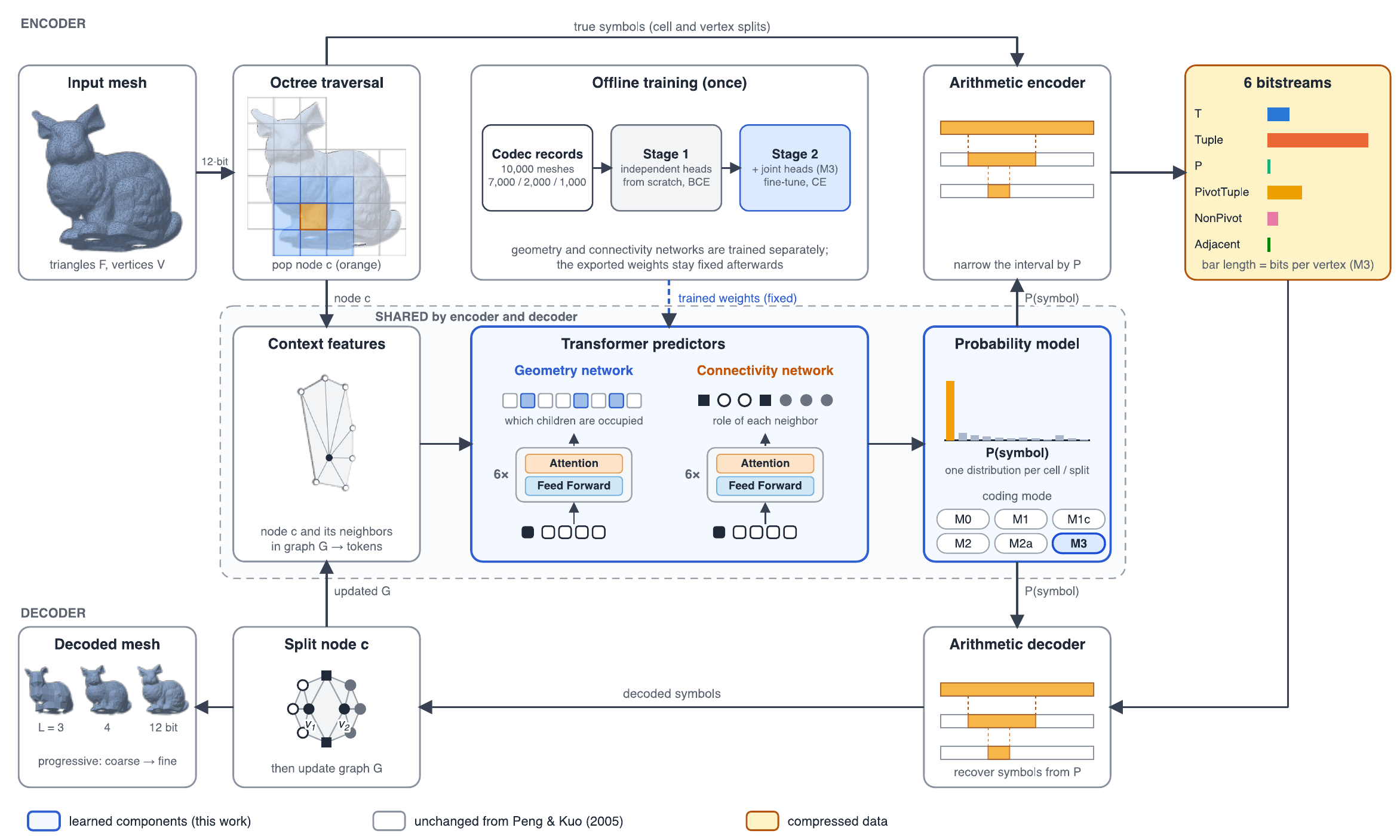}
  \caption{Overview of our progressive lossless codec. The encoder (top) visits octree cells in an importance order, builds a context token and neighbor tokens from the vertex-adjacency graph $G$, and the Transformer predictors turn them into one probability distribution per cell or vertex split, with which the arithmetic coder writes six bitstreams (bar length: bits per vertex of M3). The decoder (bottom) shares every component in the dashed box: it decodes the symbols with the same distributions, splits the node and updates $G$, and thereby reproduces the inputs of the encoder, so that one bitstream yields coarse-to-fine levels of detail. The predictors are trained once, offline, on records logged by the codec itself (Section~\ref{sec:training}). Blue: learned components (this work); gray: unchanged from Peng and Kuo~\cite{peng2005geometry}.}
  \label{fig:pipeline}
\end{figure*}

Triangle meshes are the dominant representation of 3D assets in graphics, games, AR/VR and digital archives, and their storage and transmission cost has motivated three decades of mesh compression research~\cite{deering1995geometry,taubin1998geometric,maglo2015mesh}. Archival and streaming add two requirements: the mesh must be recovered exactly at a given quantization of the vertex coordinates, and a single bitstream should be decodable \emph{progressively}, so that any prefix yields a valid level of detail that is refined as more bits arrive~\cite{hoppe1996progressive}. Production and standard codecs such as Draco~\cite{draco2024}, the Edgebreaker-based base-mesh coder of MPEG Video-based Dynamic Mesh Coding (V-DMC)~\cite{iso23090-29}, here called MPEG Edgebreaker (MEB), and AOMedia Polygonal Mesh Coding (PMC)~\cite{aomedia2024pmc} are compact and fast, but they are single-rate: their bitstream can only be decoded as a whole.

Geometry-driven progressive coders meet both requirements. The octree coder of Peng and Kuo~\cite{peng2005geometry} quantizes the vertices, builds an octree over them, and at every visited cell codes which children are non-empty and how the induced vertex split changes the vertex-adjacency graph; the decoder replays the subdivision and refines the mesh progressively. Its rate, however, is far from that of single-rate codecs. On our test set of 1,000 meshes quantized to 12 bits, the octree codec needs 22.89 bits per vertex (bpv), compared with 17.26 bpv for Draco and 12.96 bpv for PMC. This gap has two causes, both in the probability model. Since an arithmetic coder~\cite{witten1987arithmetic} spends $-\log_2 p(s)$ bits on a symbol $s$~\cite{shannon1948mathematical}, the rate is entirely determined by the probabilities it is given. First, the octree codec derives them from hand-designed combinatorial rules (\emph{pseudo-probabilities}) that are poorly calibrated to real meshes. Second, the symbols of one cell---the eight child occupancies, or the per-neighbor decisions of one vertex split---are strongly correlated, yet a model that treats them as independent ignores their mutual dependence and predicts, in particular, their count only through the product of the marginals. In our ablation, an independent neural model shrinks the streams that select a combination but inflates the count streams by 32\% (non-empty children) and 43\% (pivots) relative to a network model that keeps the codec's count coding.

We therefore keep the octree pipeline, and with it bit-identical reconstructions and single-bitstream progressivity, and replace only its probability model (Figure~\ref{fig:pipeline}). Two Transformer~\cite{vaswani2017attention} predictors, one for geometry and one for connectivity, attend from the cell or vertex split being coded to its neighbors in the adjacency graph. Every input is computed from this graph, which the decoder rebuilds from already decoded symbols, so encoder and decoder evaluate the identical network and derive identical probability tables. On top of the predictors, a joint entropy model codes all symbols of a cell together: a single softmax over the 255 non-empty child patterns, whose marginal over the pattern size replaces the separate count stream, and an autoregressive model over per-neighbor three-way split symbols that replaces three connectivity streams. Both are zero-initialized, so training starts exactly at the independent model.

Trained on meshes from ModelNet~\cite{wu2015shapenets} and Thingi10K~\cite{zhou2016thingi10k} and evaluated on 1,000 held-out test meshes at 12 bits, our codec lowers the mean per-mesh stream rate of the octree codec from 22.89 to 9.36 bpv with identical reconstructions. Including its side information, it needs 9.98 bpv, below PMC (12.96), Draco (17.26) and MEB (18.60 bpv), whose files include their headers. The margin over PMC is largest on small meshes; on meshes with more than 20,000 vertices the two codecs are on par (9.18 versus 9.11 bpv). Measured as Bj{\o}ntegaard delta rate (BD-rate)~\cite{bjontegaard2001calculation} with the Metro RMS surface distance~\cite{cignoni1998metro,cignoni2008meshlab} as distortion, the median per-mesh BD-rate over the 1,000 test meshes, side information included, is $-28.9\%$ relative to PMC, $-43.9\%$ relative to Draco and $-46.3\%$ relative to MEB. One network evaluation per octree node makes the codec GPU-bound and orders of magnitude slower than single-rate codecs, which positions it for archival and progressive streaming rather than real-time use. Our contributions are:
\begin{itemize}
  \item Transformer probability predictors for the octree codec whose inputs come solely from the adjacency graph that the decoder rebuilds, so decoding stays lossless and progressive.
  \item A joint entropy model over the symbols of a cell, zero-initialized at the independent model: a 255-way child-pattern distribution for geometry and an autoregressive split-symbol model for connectivity. Same-budget controls attribute its gain to joint modeling rather than to additional training.
  \item An evaluation on 1,000 test meshes: identical reconstructions at 41\% of the octree codec's rate, a lower mean rate than Draco, MEB and PMC, and a stream-level ablation that locates the gain in the count and split symbols.
\end{itemize}

\section{Related Work}
\label{sec:related}

\subsection{Progressive and Space-Partitioning Mesh Coding}

Progressive mesh coders transmit a coarse base mesh followed by refinements. Connectivity-driven methods build the hierarchy by mesh simplification: progressive meshes~\cite{hoppe1996progressive} code a sequence of vertex splits, progressive forest split~\cite{taubin1998progressive} and compressed progressive meshes~\cite{pajarola2000compressed} group splits into batches to amortize their cost, and valence-driven decimation~\cite{alliez2001progressive} maintains regular vertex degrees to achieve near-optimal connectivity rates. Other methods refine the mesh by incremental parametric refinement~\cite{valette2009progressive} or trade exactness for rate by coding the geometry with wavelets on semi-regular remeshes~\cite{khodakovsky2000progressive} or with spectral bases derived from the connectivity~\cite{karni2000spectral}.

Geometry-driven coders reverse the roles of geometry and connectivity. Gandoin and Devillers~\cite{gandoin2002progressive} recursively subdivide the quantized vertex set with a kd-tree, independently of the connectivity, and describe the connectivity by a compatible sequence of generalized vertex splits; the scheme handles arbitrary simplicial complexes and has been extended to out-of-core processing~\cite{du2009out}. Peng and Kuo~\cite{peng2005geometry} replaced the kd-tree by an octree and coded child occupancy and split connectivity with priority-ordered pseudo-probabilities, improving on the kd-tree coder in both geometry and connectivity; the same octree subdivision was later applied to progressive point-cloud coding~\cite{huang2006octree}. Across this family, the probabilities come from hand-crafted rules or simple adaptive frequency tables and the symbols of a node are coded separately, so the correlations among them remain unexploited; progressive coders are accordingly less compact than dedicated single-rate coders~\cite{maglo2015mesh}. We keep the octree pipeline of Peng and Kuo, and with it identical reconstructions, but replace its pseudo-probabilities by Transformer-predicted, jointly modeled distributions.

\subsection{Single-Rate and Standardized Mesh Codecs}

Single-rate codecs encode a mesh in one pass with no intermediate levels of detail. After early strip- and spanning-tree-based coders~\cite{deering1995geometry,taubin1998geometric}, region-growing connectivity coders traverse the triangles and emit one symbol per step: the cut-border machine~\cite{gumhold1998real}, Edgebreaker~\cite{rossignac1999edgebreaker}, which guarantees at most two bits per triangle for meshes homeomorphic to a sphere and admits linear-time decoding~\cite{isenburg2001spirale}, and valence coders~\cite{alliez2001valence}; later coders exploit geometry in the traversal~\cite{kalberer2005freelence,lee2002angle} or handle non-manifold meshes~\cite{mamou2009tfan}. Geometry is typically quantized, predicted from decoded neighbors, most commonly with the parallelogram rule~\cite{isenburg2002compressing}, and entropy-coded with adaptive contexts~\cite{marpe2003context}.

These ideas underlie the production and standard codecs we compare against: Draco~\cite{draco2024} combines Edgebreaker connectivity with quantization-based geometry prediction; the static base-mesh coder of V-DMC~\cite{iso23090-29,choi2022overview} uses an Edgebreaker-family connectivity coder; and AOMedia PMC~\cite{aomedia2024pmc} codes connectivity with a corner table and quantization-based geometry. MPEG has also standardized video-based and geometry-based point cloud coding~\cite{schwarz2019emerging,graziosi2020overview}, whose octree occupancy coding is closely related to our geometry stream. Single-rate codecs are fast and compact, but their bitstreams can only be decoded as a whole, and their entropy models are hand-designed adaptive contexts. Our codec occupies a different design point: progressive reconstruction from a single bitstream at a lower mean per-mesh rate than these codecs on our test set, at the price of GPU inference.

\subsection{Learned Entropy Models for 3D Geometry}

Learned compression replaces hand-designed probability models by neural networks trained to minimize code length; in image coding, end-to-end optimized hyperprior models~\cite{balle2017end,balle2018variational} were extended with PixelCNN-style~\cite{oord2016conditional} autoregressive contexts~\cite{minnen2018joint,mentzer2018conditional}. For 3D data, octree-structured point-cloud coders predict the eight-bit occupancy symbol of each node from its ancestors: OctSqueeze~\cite{huang2020octsqueeze} and its multi-sweep extension~\cite{biswas2020muscle} use ancestor features, VoxelContext-Net~\cite{que2021voxelcontext} adds voxelized neighborhoods, OctAttention~\cite{fu2022octattention} attends over large sibling contexts, later Transformer and hierarchical models reduce the cost of these contexts~\cite{song2023efficient,cui2023octformer,jin2024ecm,wang2025topnet}, and voxel- and sparse-tensor models target dense point clouds~\cite{nguyen2021lossless,wang2023sparse,mao2022learning}. These coders already predict the occupancy of a node as one categorical symbol over all child patterns; our geometry model adopts this idea for the mesh codec, where it additionally unifies the separately coded count and pattern streams.

These models target point clouds, which have no connectivity to code. Learned mesh models either generate meshes autoregressively with Transformers~\cite{nash2020polygen,siddiqui2024meshgpt}, produce lossy progressive representations~\cite{chen2023neural}, or compress large collections of shapes through learned implicit representations~\cite{ren2025neural}; none of them provides exact, progressive coding of a given mesh. Concurrently with our work, OctMesh~\cite{feng2026octmesh} codes geometry and connectivity on a shared octree with neural predictors; we instead build on the Peng--Kuo vertex-split representation and model all symbols of a node jointly. Finally, because code length equals the negative log-likelihood, a learned entropy model must be calibrated, not merely accurate. Modern networks are often miscalibrated~\cite{guo2017calibration}, and popular training choices such as focal loss~\cite{lin2017focal} and label smoothing~\cite{szegedy2016rethinking} deliberately reshape the loss or the targets to improve accuracy. Their effect on calibration, and hence on coded rate, is rarely examined in learned entropy coding; we measure it for class weighting in our codec.

\section{Method}
\label{sec:method}

\subsection{Background: The Octree Progressive Codec}
\label{sec:background}

\begin{figure*}[t]
  \centering
  \includegraphics[width=\textwidth]{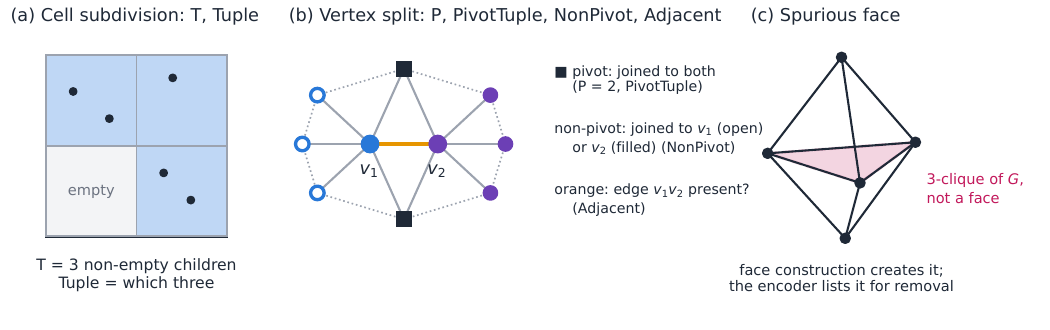}
  \caption{Symbols of the Peng--Kuo codec. (a) Subdividing a cell codes T, the number of non-empty children, and Tuple, which children they are (2D sketch; an octree cell has eight children). (b) The induced vertex split replaces a vertex by $v_1$ and $v_2$: each pivot (square) is connected to both, each non-pivot to one of them (open: $v_1$, filled: $v_2$), and Adjacent states whether $v_1$ and $v_2$ are connected. (c) Faces are recovered from $G$, so a 3-clique that is not a face of the input, here the face shared by two tetrahedra, is created as a spurious face; our encoder lists such faces in the side information (Section~\ref{sec:setup}).}
  \label{fig:pengkuo}
\end{figure*}

\paragraph{Pipeline.} The vertex coordinates are quantized to $L=12$ bits per axis inside a cube whose side equals the longest edge of the bounding box of the vertices referenced by faces, and an octree is built over the quantized vertices. Cells are visited in the prioritized order of Peng and Kuo~\cite{peng2005geometry}: a cell's importance is the product of its valence in the current vertex-adjacency graph $G$, its size and its mean distance to its neighbors in $G$. At each visited cell the encoder codes two things: which of the eight children are non-empty (the geometry), and how the vertex split induced by this subdivision changes the adjacency relations of $G$ (the connectivity). A split replaces a vertex by two new vertices $v_1$ and $v_2$; each neighbor of the split vertex is either a pivot, which remains adjacent to both $v_1$ and $v_2$, or a non-pivot, which remains adjacent to only one of them~\cite{peng2005geometry}. Faces are not coded; they are recovered from $G$ with the face-construction rule of~\cite{peng2005geometry}. Figure~\ref{fig:pengkuo} illustrates these symbols.

\paragraph{Streams.} The output consists of six arithmetically coded streams and a small header. Geometry uses T, the number of non-empty children, and Tuple, which children they are. Connectivity uses P, the number of pivots; PivotTuple, which neighbors are pivots; NonPivot, the assignment of each non-pivot neighbor to $v_1$ or $v_2$; and Adjacent, whether $v_1$ and $v_2$ are adjacent. The original codec~\cite{peng2005geometry} codes Tuple and PivotTuple with hand-designed per-element priorities that act as \emph{pseudo-probabilities}: Tuple sorts the candidate child combinations by the sum of their priorities and codes the rank of the true one, and PivotTuple builds a table over the candidate pivot sets from the priorities. NonPivot predicts the side of each non-pivot from its distance to $v_1$ and $v_2$ and codes a correction bit. T, P and Adjacent use adaptive probability tables~\cite{witten1987arithmetic}. We refer to this configuration as M0.

\paragraph{Decoder symmetry.} The decoder replays the identical subdivision. It rebuilds $G$ from the symbols decoded so far, and every quantity that selects a probability table---the visiting order, the cell features and the neighbor set---is computed from $G$ alone. The decoder therefore obtains exactly the tables used by the encoder, so connectivity is reconstructed losslessly and geometry up to the quantization error of the leaf cells. Any probability model whose inputs are functions of $G$ and whose evaluation is deterministic inherits this guarantee; these are the constraints our predictors must satisfy. The arithmetic coder receives integer frequency tables computed from the predicted probabilities, which costs less than 0.01\% of the code length (Supplement~S8). The networks are evaluated in fp32 with batch size one, on the CPU single-threaded and on the GPU by replaying a recorded CUDA graph~\cite{nvidia2025cudagraphs}, so the outputs are deterministic for a given binary and device. Because floating-point outputs may differ between GPU models, the encoder records the GPU model in the header and the decoder refuses to run on a different one; Section~\ref{sec:limitations} discusses this restriction. In our experiments, every coding mode decoded all 1,000 test meshes to exactly the reconstruction of M0.

\subsection{Transformer Probability Predictors}
\label{sec:predictors}

\begin{figure*}[t]
  \centering
  \includegraphics[width=0.9\textwidth]{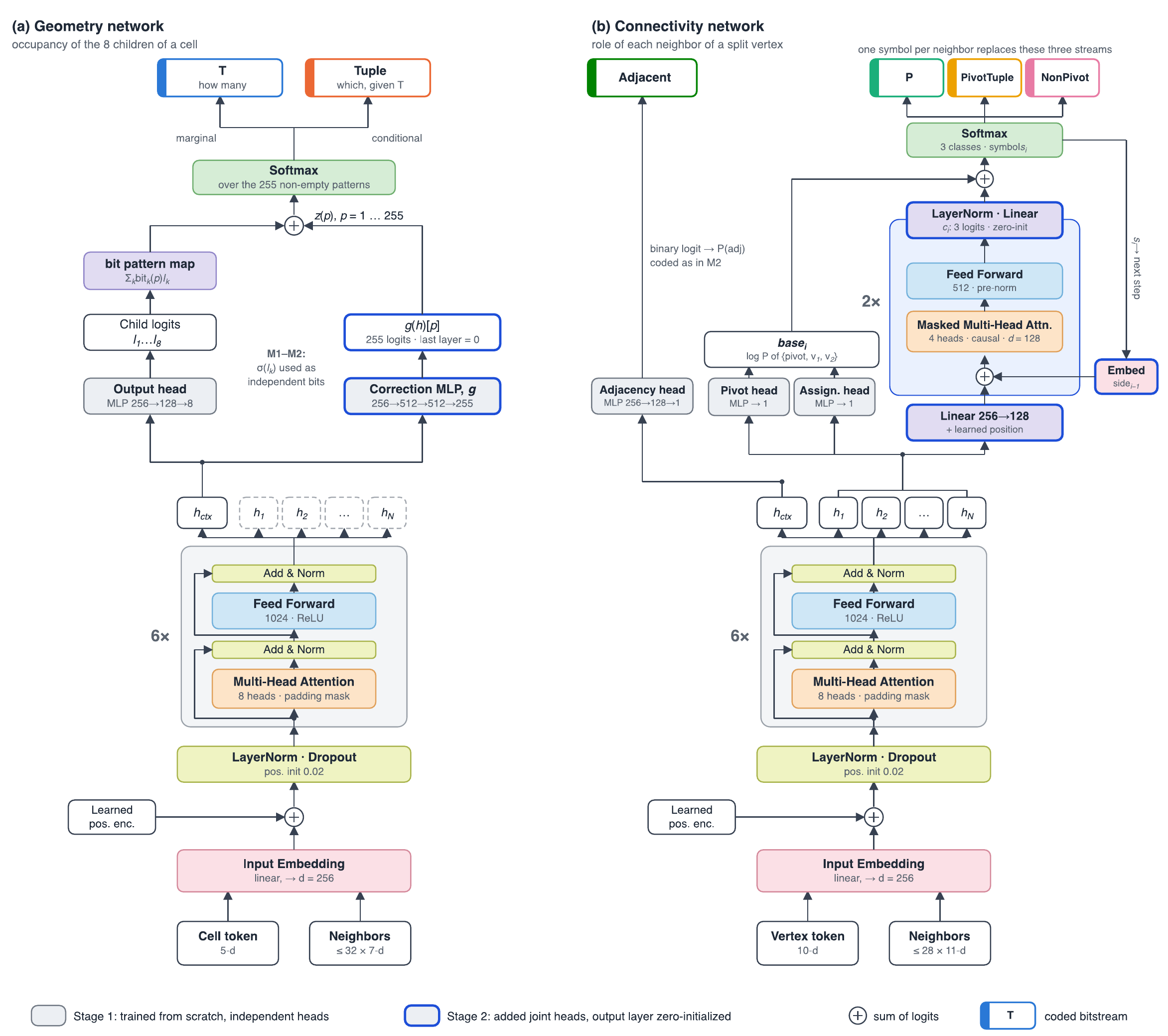}
  \caption{Geometry (a) and connectivity (b) predictors. Both use a six-layer Transformer encoder over one context token and up to 32 (geometry) or 28 (connectivity) neighbor tokens, with layer normalization after the embedding. Gray boxes are trained in Stage~1 with independent heads and serve modes M1 to M2; blue boxes are the joint heads added in Stage~2 for M3, whose output layers are zero-initialized, so that M3 starts exactly at M2. (a) The child logits and a correction MLP $g$ form one softmax over the 255 non-empty patterns (Equation~\ref{eq:joint_geom}); T and Tuple are its marginal and conditional. (b) A causal Transformer adds a correction $c_i$ to $\mathrm{base}_i$, the three-class log-probability of the pivot and assignment heads (Equation~\ref{eq:joint_conn}); the resulting symbol per neighbor replaces P, PivotTuple and NonPivot, while Adjacent stays a binary head.}
  \label{fig:networks}
\end{figure*}

\paragraph{Objective.} An arithmetic coder spends
\begin{equation}
  c(s) = -\log_2 p(s)
  \label{eq:codelength}
\end{equation}
bits on a symbol $s$ with model probability $p(s)$~\cite{shannon1948mathematical}, so the rate is determined entirely by the probability model. Our predictors are therefore not classifiers: their task is to assign well-calibrated probabilities to the symbols that actually occur.

\paragraph{Architecture.} Two predictors, one for geometry and one for connectivity, use the same Transformer encoder architecture~\cite{vaswani2017attention}, with separate weights. The entity being refined---a cell for geometry, a vertex split for connectivity---is represented by one \emph{context token}, and its neighbors in $G$ by \emph{neighbor tokens}. Both models use $d_{\mathrm{model}}=256$, eight heads, six layers and a feed-forward dimension of $1024$; because the number of neighbors varies, the neighbor tokens are padded to a fixed length (32 for geometry, 28 for connectivity), and the padded slots are masked out in attention. Each predictor has about $4.8$\,M parameters without the joint heads of Section~\ref{sec:joint}, and the two differ only in their input dimensionality and output heads. We denote by $h$ the output of the context token. The independent heads are MLPs with one hidden layer of 128 units: the geometry predictor maps $h$ to eight child-occupancy logits $l_k$, where $\sigma(l_k)$ is the probability that child $k$ is non-empty, and the connectivity predictor maps the output of neighbor token $i$ to a pivot logit $a_i$ and an assignment logit $b_i$, and $h$ to an adjacency logit. Figure~\ref{fig:networks} shows both predictors.

\paragraph{Features.} All features are computed identically by encoder and decoder from $G$, with coordinates expressed in the codec unit cube and the bounding-box center at the origin. For geometry, each neighbor token holds the position of the neighbor center relative to the cell center (normalized by the bounding-box size), its distance and the level difference (7 dimensions); the context token holds the cell center, its level and the number of neighbors (5 dimensions); up to 32 neighbors are used. For connectivity, each neighbor token holds the position and distance of the neighbor relative to $v_1$ and $v_2$, the regularity of the triangle it forms with $v_1$ and $v_2$ (area over squared semi-perimeter, normalized to 1 for an equilateral triangle), and the neighbor valence capped at 55 (11 dimensions); the context token additionally holds the coordinates of $v_1$ and $v_2$ and the edge length (10 dimensions); up to 28 neighbors are used. Neighbors are inserted in the order of their cell centers fixed by the codec; geometry tokens beyond 32 neighbors are dropped, connectivity records with more than 28 neighbors are coded with M0, and empty slots are padded and masked. Supplement~S5 reports how rarely these limits are exceeded. The order of the neighbor tokens is encoded by a learned positional embedding; as is common for Transformer encoders~\cite{devlin2019bert}, the positional table is initialized at scale $0.02$, so that it does not dominate the small-magnitude geometric features, and layer normalization~\cite{ba2016layer} is applied to the sum of the token and positional embeddings. Removing this normalization raises the connectivity rate by only $0.2$--$0.3\%$ over two seeds (Supplement~S5).

\subsection{Coding Modes and Joint Entropy Modeling}
\label{sec:joint}

\paragraph{Coding modes.} How the predictor outputs become probability tables defines a \emph{coding mode}. M0 is the original codec without a network. M1 replaces the pseudo-probabilities by network probabilities but keeps the rank-based coding of~\cite{peng2005geometry}. M2 treats the per-child and per-neighbor outputs as mutually independent and forms the probability table from their product, and codes Adjacent with the probability of the adjacency head. M1c extends M1 by adding a quantized network confidence as an extra context of the adaptive tables: the expected count $\sum_k \sigma(l_k)$, rounded, for T and P, the largest tuple probability in eighths for Tuple, and the adjacency probability in sixteenths for Adjacent. M2a extends M2 by coding T, Tuple and P with the mixture $(1-w)\,P_{\mathrm{NN}} + w\,P_{\mathrm{adapt}}$ of the product table and the stream's adaptive table, with $w=0.8$, $0.2$ and $0.8$ chosen on 200 validation meshes. All modes reconstruct the same mesh and differ only in bit count. The independent mode M2 is the natural learned baseline, but its distribution of the number of non-empty children or pivots is fixed by the product of the per-child or per-neighbor marginals, so it cannot represent the dependence among the outputs of a node that determines this count. The joint model, M3, removes this assumption (Figure~\ref{fig:networks}).

\paragraph{Joint geometry model.} Let $l_k$, $k=1,\dots,8$, be the logits of the independent child-occupancy heads. Instead of multiplying the Bernoulli probabilities $\sigma(l_k)$, M3 places a single categorical distribution over the 255 non-empty child patterns $p\in\{1,\dots,255\}$:
\begin{equation}
  z(p) = \sum_{k=1}^{8} \mathrm{bit}_k(p)\, l_k + g(h)[p], \qquad P(p) = \operatorname{softmax}_p z(p),
  \label{eq:joint_geom}
\end{equation}
where $\mathrm{bit}_k(p)$ is the $k$-th bit of $p$, $g$ is a multilayer perceptron (MLP) with two hidden layers of 512 units that maps $h$ to 255 outputs, and $g(h)[p]$ is its $p$-th output, a learned correction to the logit of pattern $p$. The child count $T=\mathrm{popcount}(p)$ is the marginal of this distribution and Tuple its conditional given $T$, so no separate count head is needed and the streams T and Tuple become one symbol. The last layer of $g$ is initialized to zero, so the initial model equals M2 renormalized over the non-empty patterns.

\paragraph{Joint connectivity model.} M3 assigns each neighbor $i$, in the spatial order fixed by the codec, a single symbol $s_i\in\{\mathrm{pivot},v_1,v_2\}$ and models the sequence autoregressively:
\begin{equation}
  P(s_i \mid s_{<i}) = \operatorname{softmax}\left(\mathrm{base}_i + c_i\right),
  \label{eq:joint_conn}
\end{equation}
where $\mathrm{base}_i = \bigl(\log\sigma(a_i),\ \log\sigma(-a_i)+\log\sigma(-b_i),\ \log\sigma(-a_i)+\log\sigma(b_i)\bigr)$ is the three-class log-probability given by the pivot logit $a_i$ and the assignment logit $b_i$ of the independent heads, and $c_i$ is the output of a small causal Transformer (two layers, width 128, four heads) that takes $(h_j, s_{j-1})$, $j\le i$, as input. This symbol replaces the streams P, PivotTuple and NonPivot; in the bitstream it is written as a pivot bit, $P(s_i{=}\mathrm{pivot})$, followed for a non-pivot by a $v_1$/$v_2$ bit with the conditional probability, which splits its code length exactly. Adjacent remains a binary head. The output layer of the causal Transformer is initialized to zero, so training starts from M2 viewed as a three-class model.

\paragraph{Why zero initialization.} Because both joint models start exactly at the independent model, joint training begins from the rate of M2 rather than from scratch and is free to keep the independent solution. Section~\ref{sec:ablation} quantifies the resulting gain and discusses to what extent it can be separated from the additional training of Stage~2.

\subsection{Training}
\label{sec:training}

\paragraph{Data from the codec itself.} We draw 10,000 triangle meshes from sources such as ModelNet~\cite{wu2015shapenets} and Thingi10K~\cite{zhou2016thingi10k} and split them per mesh into 7,000 training, 2,000 validation and 1,000 test meshes. Each mesh is quantized to 12 bits and encoded by the actual codec, and at every subdivision the predictor inputs and targets are logged exhaustively, without sampling. A geometry record corresponds to one cell subdivision and its target is the occupancy pattern (1--255); a connectivity record corresponds to one vertex split and its targets are, per neighbor, the pivot flag and the assignment of a non-pivot neighbor to $v_1$ or $v_2$, plus the adjacency of $v_1$ and $v_2$. The records are packed once into memory-mapped arrays (about 65\,GB), giving 36.5 million connectivity and 154.7 million geometry records per epoch from the 6,968 training meshes whose logging completed. There is one connectivity record per vertex split, one fewer than the number of distinct 12-bit vertex positions, which is smaller than the number of vertices where vertices coincide after quantization. Because the records come from the codec itself, the training distribution matches the distribution the predictors encounter at coding time.

\paragraph{Losses.} The losses equal the code length of Equation~\ref{eq:codelength}: plain binary cross-entropy for the independent heads and categorical cross-entropy for the joint heads. We deliberately use no class weighting, focal loss or label smoothing; Section~\ref{sec:calibration} shows that class weighting degrades calibration and increases the rate.

\paragraph{Optimization.} We train with PyTorch~\cite{paszke2019pytorch} using distributed data-parallel training on eight NVIDIA RTX A5000 GPUs, bf16 mixed precision~\cite{micikevicius2018mixed} and an effective batch size of 2,048. Training proceeds in two stages. In Stage~1, the independent heads and the backbones are trained from scratch at a constant learning rate of $10^{-4}$ for up to 80 epochs, keeping the checkpoint with the lowest validation bit count (epoch 57 for connectivity; epoch 14 for geometry, whose training diverged at epoch 15). In Stage~2, the zero-initialized joint heads are placed on the Stage-1 weights and trained for two epochs with the same effective batch size, minimizing the categorical cross-entropy of the pattern for geometry and, for connectivity, the summed three-class cross-entropy of the split symbols plus the binary cross-entropy of Adjacent. Supplement~S5 lists the remaining hyperparameters and the learning-rate schedule.

\section{Experiments}
\label{sec:experiments}

\subsection{Experimental Setup}
\label{sec:setup}

\paragraph{Data.} Unless stated otherwise, results are computed on the 1,000 held-out test meshes; the validation split is used only to select checkpoints and the M2a weights. The test meshes comprise 653 OBJ, 332 OFF, 12 WRL and 3 PLY files with 8 to 130,747 referenced vertices (median 2,097, mean 7,023). For detailed analysis we additionally use four classic benchmark meshes: fandisk, horse, bunny and feline. Horse and bunny also occur in the test split; an identical copy of bunny is also in the training split and one of horse in the validation split, a version of fandisk is in the validation split, and feline is in no split. Excluding the 76 test meshes that have a near-identical training or validation mesh changes the mean rate including side information only from 9.98 to 9.89\,bpv (Supplement~S5), so we report all 1,000 meshes. The offline code-length evaluations in Sections~\ref{sec:ablation} and~\ref{sec:calibration} run the networks on the records logged by the codec and cover the 997 meshes whose logging completed. Below, \emph{Peng--Kuo} denotes the octree codec of~\cite{peng2005geometry} with its original probabilities, i.e., coding mode M0. All codecs receive the same input: polygonal faces are triangulated, and unreferenced vertices and degenerate faces are removed.

\paragraph{Baselines.} We compare against (i) our C++ re-implementation of the octree codec of Peng and Kuo~\cite{peng2005geometry} (M0), which under the conditions of their Table~1 comes within 0.0--0.7\,bpv of their published geometry rates on horse, bunny and fandisk and is 0.5--0.7\,bpv above their connectivity rates; (ii) Draco 1.5.7~\cite{draco2024}, a single-rate codec that combines Edgebreaker-based connectivity coding~\cite{rossignac1999edgebreaker} with quantization-based geometry coding, in mesh mode at its maximum compression level (cl~10, 12 bits); (iii) the MPEG Edgebreaker (MEB) static base-mesh coder of the V-DMC test model~\cite{iso23090-29,choi2022overview}, run as \texttt{ebEncode} with its default degree traversal; and (iv) AOMedia PMC v18.0b~\cite{aomedia2024pmc} in its lossless configuration, which uses corner-table connectivity coding and quantization-based geometry coding. At every bit depth $L$, every codec codes the same quantized mesh: the integer coordinates $\min(\lfloor (v-v_{\min})\,2^{L}/\ell \rfloor,\,2^{L}-1)$ on the cube of side $\ell$ (the longest bounding-box edge). Draco, MEB and PMC receive these integers as coordinates and quantize them at $L$ bits, which maps them to themselves; the lossless check below confirms this for every decoded mesh. Vertices that fall onto the same grid point are coded once by the octree codecs, whereas MEB and PMC, and partly Draco, code each of them; at 12 bits, 24\% of the referenced test vertices share a grid point with another vertex, mostly duplicated vertices of the source files. We therefore also give the single-rate codecs the mesh with coincident grid points merged and report the smaller of their two files. All decodes were verified lossless at every bit depth; Supplement~S5 gives the check, the exact command lines of the baselines and the training and evaluation settings.

\paragraph{Metrics.} The rate is measured in bits per vertex (bpv): total bits divided by the number of referenced vertices, with the same denominator for all codecs. For the two octree codecs the rate is the sum of the six streams; Draco, MEB and PMC are measured by their complete files, including headers. The side information of the octree codecs is treated separately below. Distortion is measured by point-to-point (D1) and point-to-plane (D2) PSNR computed with pc\_error~\cite{tian2017geometric} (peak $2^{12}-1$), and by the Metro~\cite{cignoni1998metro} RMS and Hausdorff surface distances computed with PyMeshLab~\cite{cignoni2008meshlab} from $\min(10^6,\max(10^5,10V))$ surface samples, relative to the bounding-box diagonal; we plot Metro RMS, because the Hausdorff distance is set by a single worst point and dominated by the quantization-grid size. Rate--distortion curves are measured at quantization levels $L=6,\dots,12$ and summarized by the Bj{\o}ntegaard delta rate (BD-rate)~\cite{bjontegaard2001calculation}: a cubic fit of $\log_{10}$ rate over quality ($-20\log_{10}$ of the Metro RMS distance, or PSNR), averaged over the overlapping quality range. Negative values mean fewer bits than the reference.

\paragraph{Side information.} Besides the six streams, the decoder of both octree codecs needs a few values per mesh: the bit depth, the two valence bounds that size the adaptive tables, the quantization cube (origin and side), for the learned modes the origin of the predictor coordinate frame, and a list of spurious faces. The list is needed because faces are not coded but recovered from $G$ (Section~\ref{sec:background}): a 3-clique of $G$ that is not a face of the input, such as the equator of two tetrahedra glued along a face, cannot be told apart from a face, so the face construction creates it. Peng and Kuo regard such facets as rare and remove them by inserting extra vertices before coding~\cite{peng2005geometry}, which changes the mesh; we keep the mesh and transmit the spurious faces instead. At 12 bits they occur in 841 of the 1,000 test meshes (at most 15,323 per mesh). Peng--Kuo needs the same information but does not count it in its rate. To compare with Peng--Kuo on equal terms, all comparisons with it, including the coding-mode ablation, use the stream rates of both codecs, without side information; the side information of the two codecs differs only by the 39-bit predictor frame of our codec, which averages to 0.09\,bpv over the test meshes. Against Draco, MEB and PMC, whose files include all header information, we additionally report our rate including side information, measured as the size of the side-information file our codec writes. Appendix~\ref{sec:app_prefix} gives its format. At 12 bits, the side information adds 0.62\,bpv on average (median 0.22\,bpv; the fixed header dominates on the smallest meshes) and 0.10\,bpv on meshes with more than 20,000 vertices; at 6 to 11 bits it adds 0.56 to 0.61\,bpv on average.

\paragraph{Implementation.} The codec runs as a CUDA build on LibTorch 2.6.0 (CUDA 12.4). Rate and distortion are measured on NVIDIA RTX 2080 Ti GPUs. Timing uses one NVIDIA RTX 4070 and one core of an Intel Xeon E5-2630 v4 for our codec and one core for the baselines. Times are wall-clock times of the encoder and decoder processes, including file I/O, model loading and CUDA initialization: one run per test mesh, with two meshes timed at once on separate GPUs and CPU sockets, and the median of five runs after a warm-up run on the benchmark meshes.

\subsection{Lossless Compression Rate}
\label{sec:rate}

\begin{table}[t]
  \centering
  \caption{Lossless compression rate at 12 bits in bits per vertex (bpv $\downarrow$): the four benchmark meshes and means of per-mesh rates over the 1,000 test meshes. The individual test and high-resolution meshes are listed in Table~\ref{tab:meshes}. M0 and Ours count the six streams; the last row adds their side information (Section~\ref{sec:setup}), which the files of the single-rate codecs already contain. M0 is Peng--Kuo, Ours is M3. Best per row in bold.}
  \label{tab:rate}
  \small
  \setlength{\tabcolsep}{3.5pt}
  \begin{tabular}{@{}lccccc@{}}
    \toprule
    Mesh & Draco $\downarrow$ & MEB $\downarrow$ & PMC $\downarrow$ & M0 $\downarrow$ & Ours $\downarrow$ \\
    \midrule
    horse   & 17.31 & 17.11 & 14.82 & 18.81 & \textbf{14.43} \\
    bunny   & 12.10 & 13.49 & \textbf{10.32} & 18.44 & 11.11 \\
    fandisk & 12.52 & 14.38 & \textbf{9.50} & 21.65 & 11.42 \\
    feline  & 16.35 & 16.14 & \textbf{14.37} & 18.64 & 14.55 \\
    \midrule
    Test-set mean & 17.26 & 18.60 & 12.96 & 22.89 & \textbf{9.36} \\
    \quad incl.\ side info & 17.26 & 18.60 & 12.96 & 23.42 & \textbf{9.98} \\
    \bottomrule
  \end{tabular}
\end{table}

\paragraph{Test set.} Table~\ref{tab:rate} reports the rates. On the 1,000 test meshes our codec reaches a mean per-mesh rate of 9.36 bpv, below PMC (12.96), Draco (17.26), MEB (18.60) and Peng--Kuo (22.89), whose reconstruction it reproduces exactly. The advantage is not driven by a few meshes: our codec is smaller than Draco on 98\% of the test meshes, than MEB on 99\% and than PMC on 84\%. Including side information, the mean rises to 9.98\,bpv, and our codec remains smaller than Draco on 98\%, than MEB on 98.5\% and than PMC on 82\% of the test meshes.

\paragraph{Benchmark meshes and mesh size.} On the four benchmark meshes the picture is mixed. Our codec is the smallest on horse (14.43 vs.\ 14.82 bpv for PMC), whereas PMC is smaller on bunny (10.32 vs.\ 11.11), fandisk (9.50 vs.\ 11.42) and feline (14.37 vs.\ 14.55). This agrees with the dependence on mesh size (Supplement~S1): below 1,000 vertices our codec averages 10.46 bpv (11.93 including side information) against 17.95 bpv for PMC, whereas above 20,000 vertices it averages 9.08 (9.18) against 9.11 bpv and is smaller on 55\% of these meshes. The large test-set margin therefore reflects in part the many small meshes in the test set (median 2,097 vertices); Supplement~S1 gives the mean, the median, the bit-weighted rate and the win rate of every codec in each size bin. The individual large meshes of Table~\ref{tab:meshes} confirm this picture. On the three test meshes from Thingi10K and ModelNet10 (38,364 to 52,597 vertices) our codec is 12 to 18\% below PMC on 1146177 and 81111 and equal to it on bed\_0085, whereas PMC is 3\% smaller on MaxPlanck. Of the high-resolution meshes, which are in no split of our data, our codec is the smallest on Happy Buddha (9.07 vs.\ 9.78\,bpv for PMC), whereas PMC is smaller on Lucy (10.36 vs.\ 11.12) and Head (5.31 vs.\ 7.07); relative to Peng--Kuo our codec saves 24 to 51\% on all three. On these meshes the side information adds at most 0.19\,bpv; it changes only bed\_0085, where PMC becomes smaller by 0.4\%.

\subsection{Rate--Distortion}
\label{sec:rd}

\begin{figure*}[t]
  \centering
  \includegraphics[width=\textwidth]{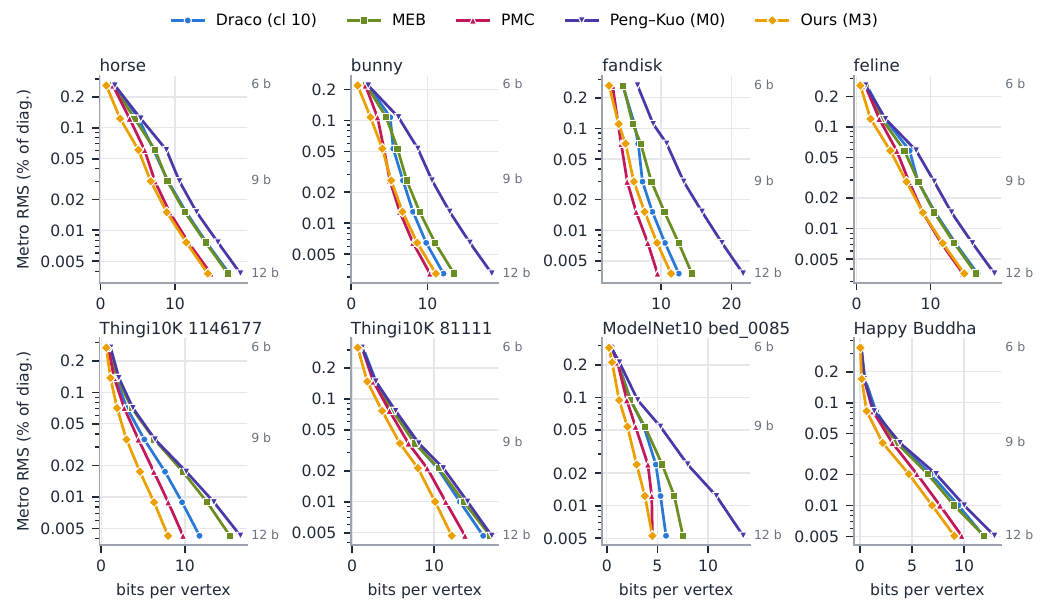}
  \caption{Rate--distortion curves on the four benchmark meshes (top), three test meshes and Happy Buddha (bottom) for quantization levels 6 to 12 bits (MaxPlanck, Head and Lucy in Figure~\ref{fig:rd_app}): Metro RMS distance (percent of the bounding-box diagonal, log scale) versus total bits per vertex for Draco (mesh, cl 10), Peng--Kuo (M0), ours (M3), MPEG Edgebreaker and AOMedia PMC. Lower-left is better. All codecs code the same quantized mesh at each level, so their points have the same distortion and differ only in rate; the labels at the right edge give the level. Our curve lies to the left of Draco and Peng--Kuo at every level and to the left of PMC at low levels, while PMC needs fewer bits on fandisk from 7 bits, on bunny from 9 bits and on feline from 10 bits.}
  \label{fig:rd}
\end{figure*}

\paragraph{Identical distortion.} The octree subdivision does not depend on the probability model, and lossless coding recovers only the symbols, so our codec and Peng--Kuo reconstruct exactly the same mesh at every level (our codec uses the same predictors, trained on records of 12-bit encodes, at every level); across all 1,000 test meshes and seven levels, D1, D2, Metro RMS and Metro Hausdorff indeed match exactly. The single-rate codecs code the same quantized mesh losslessly (Section~\ref{sec:setup}), so all five rate--distortion curves differ only along the rate axis (Figure~\ref{fig:rd}), and the BD-rate is the same under Metro RMS, D1 and D2 PSNR to within 0.1 points on the test meshes. Letting each codec quantize the floating-point input itself, as we did initially, makes the single-rate codecs pay for coincident vertices that the octree codecs merge, which favors our codec most at low bit depths.

\paragraph{Benchmark meshes.} With Metro RMS as distortion and our side information included, our codec has a BD-rate of $-27.4\%$ relative to Draco on average, with $-30.9\%$ on horse, $-28.4\%$ on bunny, $-21.7\%$ on fandisk and $-28.7\%$ on feline; with the stream rates of both codecs it is $-45.8\%$ relative to Peng--Kuo (from $-39.1\%$ to $-53.2\%$ per mesh). Relative to MEB, our codec has a BD-rate of $-28.7\%$ on average with side information included, from $-24.9\%$ on feline to $-31.8\%$ on bunny. Relative to PMC, the strongest single-rate codec, the advantage is smaller and not uniform: the BD-rate is $-15.1\%$ on horse, $-7.4\%$ on bunny and $-13.8\%$ on feline, but $+12.1\%$ on fandisk, $-6.1\%$ on average. Unlike these codecs, however, our codec produces all levels from one progressive bitstream.

\paragraph{Test set.} The four benchmark meshes are a small sample, so we also computed the BD-rate on every one of the 1,000 test meshes ($L=6,\dots,12$). With our side information included at every level, the per-mesh BD-rate has a median of $-43.9\%$ relative to Draco, $-46.3\%$ relative to MEB and $-28.9\%$ relative to PMC, negative on 99\%, 99\% and 93\% of the meshes; relative to Peng--Kuo, with the stream rates of both, the median is $-58.7\%$ ($-55.1\%$ with the side information of both). The gain is largest at low rates: restricted to 10 to 12 bits, the median is $-42.2\%$ relative to Draco and $-24.9\%$ relative to PMC, and on meshes with more than 20,000 vertices it falls to $-22.2\%$ and $-4.9\%$, with our codec ahead of PMC on 60\% of these meshes. Likewise, on the benchmark meshes our 12-bit rate is only 8 to 17\% below Draco (Table~\ref{tab:rate}), whereas the BD-rate, which averages over all levels, is $-22$ to $-31\%$.

\paragraph{Individual large meshes.} On the three large test meshes of Figure~\ref{fig:rd}, the BD-rate relative to PMC, with side information included, is $-25.7\%$ on 1146177, $-16.1\%$ on 81111 and $-29.2\%$ on bed\_0085, and $-10$ to $-21\%$ when restricted to 10 to 12 bits; on MaxPlanck it is $-10.7\%$, but $+2.9\%$ at 10 to 12 bits. On the high-resolution meshes the BD-rate over all levels relative to PMC ranges from $-16.9\%$ (Head) to $-30.8\%$ (Happy Buddha), again mostly from the low rates. Restricted to 10 to 12 bits, our codec remains ahead of Draco ($-8.7$ to $-26.0\%$) and Peng--Kuo ($-28.7$ to $-52.8\%$, stream rates), but relative to PMC only Happy Buddha gains ($-9.1\%$), while Lucy ($+3.5\%$) and Head ($+23.1\%$) lose, consistent with Table~\ref{tab:meshes}.

\paragraph{Progressive decoding.} The points above are separate encodes, one per bit depth. We also decoded prefixes of one 12-bit stream of each benchmark mesh and of eight test meshes, charging each prefix its cumulative bits divided by the full vertex count. A prefix reaches the Metro RMS distance of the separate $L$-bit encode with a median of 0.8\% more bits for $L=7,\dots,11$, whereas the seven separate streams together are 4.1 times the size of the one stream. This requires removing each spurious face as soon as its three vertices are final (Appendix~\ref{sec:app_prefix}).

\subsection{Ablation: From Pseudo-Probabilities to Joint Modeling}
\label{sec:ablation}

To trace the gain to the coding mode we encode the 1,000 test meshes with the six modes of Section~\ref{sec:joint}. M1, M1c, M2 and M2a use the Stage-1 predictors, and M3 uses the Stage-2 predictors with joint heads. Every mode reconstructs exactly the same mesh as M0 on all 1,000 meshes. Table~\ref{tab:ablation} reports bit-weighted rates (total bits divided by the total number of referenced vertices), which reflect the share of each stream in the total size; they therefore differ from the per-mesh means in Table~\ref{tab:rate}; Supplement~S4 gives the same ablation as per-mesh means. Table~\ref{tab:ablation} lists all six streams.

\begin{table}[t]
  \centering
  \caption{Coding-mode ablation on the 1,000 test meshes: bits per vertex per stream (bit-weighted, $\downarrow$). The oracle, a diagnostic computed on the test set, picks for each stream the best of M0--M2a. In M3 the geometry code length splits exactly into T and Tuple, $-\log P(p) = -\log P(T) - \log P(p \mid T)$, and each three-way split symbol is written as a pivot bit (PivotTuple) followed, for a non-pivot, by a $v_1$/$v_2$ bit (NonPivot), so P carries data only for the splits with more than 28 neighbors, which are coded with M0. All modes reconstruct the identical mesh; percentages are computed from unrounded values.}
  \label{tab:ablation}
  \footnotesize
  \setlength{\tabcolsep}{2.2pt}
  \begin{tabular}{@{}lcccccccr@{}}
    \toprule
    Mode & T & Tuple & P & PivT. & NonP. & Adj. & Total & vs.\ M0 \\
    \midrule
    M0 & 1.68 & 9.52 & 0.60 & 3.34 & 1.06 & 0.25 & 16.46 & --- \\
    M1 & 1.68 & 6.37 & 0.60 & 2.63 & 0.65 & 0.25 & 12.19 & $-25.9\%$ \\
    M1c & 1.50 & 6.13 & 0.54 & 2.63 & 0.65 & 0.14 & 11.60 & $-29.5\%$ \\
    M2 & 2.21 & 5.67 & 0.86 & 1.72 & 0.90 & 0.14 & 11.49 & $-30.2\%$ \\
    M2a & 1.63 & 5.47 & 0.60 & 1.72 & 0.90 & 0.14 & 10.45 & $-36.5\%$ \\
    Oracle & 1.50 & 5.47 & 0.54 & 1.72 & 0.65 & 0.14 & 10.02 & $-39.1\%$ \\
    \midrule
    M3 & \textbf{1.09} & \textbf{5.05} & 0.00 & 1.74 & \textbf{0.55} & \textbf{0.14} & \textbf{8.57} & $-47.9\%$ \\
    \bottomrule
  \end{tabular}
\end{table}

\paragraph{Learned probabilities alone (M0$\rightarrow$M1).} Replacing only the pseudo-probabilities by network probabilities reduces the total from 16.46 to 12.19\,bpv ($-25.9\%$). The reduction comes from the streams that use pseudo-probabilities in M0: Tuple falls from 9.52 to 6.37\,bpv, PivotTuple from 3.34 to 2.63 and NonPivot from 1.06 to 0.65. T, P and Adjacent, which use adaptive tables in both modes, are unchanged.

\paragraph{Independence fails on counts (M1$\rightarrow$M2).} Treating the per-child and per-neighbor outputs as independent improves the streams that select a combination (Tuple $-11\%$, PivotTuple $-35\%$) but worsens the streams that code a count: T rises from 1.68 to 2.21\,bpv ($+32\%$), P from 0.60 to 0.86 ($+43\%$), and NonPivot from 0.65 to 0.90. A count depends on the joint behavior of all outputs of a node, which the product of marginals misrepresents; as a result, M2 is only 5.7\% smaller than M1.

\paragraph{Adaptive tables compensate only partly (M1c, M2a).} Using the network confidence as context for the adaptive tables (M1c) saves 4.8\% over M1. Blending the product table with an adaptive table (M2a) recovers most of the loss of M2 on T and P (1.63 and 0.60\,bpv) and saves 9.1\% over M2, reaching 10.45\,bpv. Both techniques compensate for the independence assumption without removing it.

\paragraph{Joint modeling (M3).} With the joint heads and Stage-2 fine-tuning, the rate falls to 8.57\,bpv, 47.9\% below M0 and 18.0\% below M2a. The count stream T, the weakest point of the independent model, falls to 1.09\,bpv ($-35\%$ vs.\ M0, $-51\%$ vs.\ M2), and the split symbols that replace P, PivotTuple and NonPivot need 2.29\,bpv, 34\% less than in M2. This gain cannot be obtained by combining independent modes: the per-stream oracle needs 10.02\,bpv, whereas M3 needs 14.4\% less (11.8\% less for geometry and 20.4\% less for connectivity). Nor is it concentrated on a few meshes: M3 is the smallest of the six modes on every one of the 1,000 test meshes, with a median per-mesh reduction of 24.8\% relative to M2a and 60.9\% relative to M0.

\paragraph{Same-budget controls.} From M2 to M3 both the coding mode and the predictor change, because Stage~2 also fine-tunes the backbone. To separate the two, we repeated Stage~2 with the same budget for controls and measured their code lengths under the integer tables of the coder on the 997 logged test meshes (Section~\ref{sec:setup}). All rates in this paragraph are total bits over total vertices. Training the independent heads for the same budget lowers the rate by only 0.9\% for geometry (one run) and 0.6\% for connectivity (mean of three runs). The joint connectivity network with $c_i$ fixed to zero reaches 3.52\,bpv, the same as the independent heads, against 2.35\,bpv with $c_i$. For geometry, fixing $g$ to zero keeps most of the gain (6.39\,bpv, against 7.71 for the independent heads and 6.07 with $g$), because coding the child pattern as one symbol already represents the count; $g$ removes a further 5\%. The geometry gain thus comes mostly from coding the pattern as one symbol, trained with its likelihood, and less from the learned interaction between children. Five joint connectivity runs, two of them from reseeded Stage-1 models, lie within 0.5\% (Supplement~S5).

\paragraph{Where the context comes from.} Our predictors read the vertex-adjacency graph because the decoder rebuilds it, not because it is the only decodable context. Replacing the neighbor tokens of the geometry model by the 32 nearest cells of the decoder-known octree front, in the manner of octree context models for point clouds~\cite{fu2022octattention} and with everything else unchanged, gives the better context: 6.82\,bpv against 7.78 for our Stage-1 model, and 5.32 against 6.07 after joint training, that is $12.4\%$ and $12.5\%$ less (three adjacency Stage-1 seeds span 0.03\,bpv). The joint gain is the same on either context ($-22.1\%$ against $-22.0\%$), so the two improvements are independent: joint modeling is the larger of them and does not rest on the adjacency context, which is an axis we did not optimize. Supplement~S7 gives the construction and the full table.

\subsection{Calibration versus Ranking Accuracy}
\label{sec:calibration}

By Equation~\ref{eq:codelength}, an arithmetic coder pays for miscalibrated probabilities even when they rank the outcomes correctly. We therefore examine two training choices on the connectivity model by both their ranking quality, measured by the area under the receiver operating characteristic (ROC) curve (AUC)~\cite{fawcett2006introduction}, and their calibration, measured by the expected calibration error (ECE)~\cite{guo2017calibration}.

\begin{table}[t]
  \centering
  \caption{Effect of class weighting on the connectivity model with independent heads, trained from the Stage-1 weights with the Stage-2 budget and evaluated on all records of the 997 logged test meshes. OFF: plain binary cross-entropy (adopted); ON: positive-class weights $w=2.932$ (pivot) and $0.0824$ (adjacency); ON, corrected: $\log w$ subtracted from the ON logits. Rates are ideal code lengths, which the integer tables of the coder match to within 0.01\%; split symbols are the three-way symbols of Equation~\ref{eq:joint_conn} with $c_i=0$. Mean prediction: average predicted probability against the positive rate (0.272 pivot, 0.932 adjacency).}
  \label{tab:classweight}
  \footnotesize
  \setlength{\tabcolsep}{2pt}
  \begin{tabular}{@{}lccc@{}}
    \toprule
    Metric & OFF & ON & ON, corrected \\
    \midrule
    Adjacent (bpv $\downarrow$) & \textbf{0.135} & 0.296 ($+119\%$) & 0.136 ($+0.6\%$) \\
    Split symbols (bpv $\downarrow$) & \textbf{3.388} & 3.864 ($+14.0\%$) & 3.391 ($+0.1\%$) \\
    Pivot AUC $\uparrow$ / ECE $\downarrow$ & 0.923 / \textbf{0.011} & 0.923 / 0.106 & 0.923 / \textbf{0.011} \\
    Adj. AUC $\uparrow$ / ECE $\downarrow$ & 0.947 / \textbf{0.004} & 0.947 / 0.135 & 0.947 / \textbf{0.004} \\
    Mean pred., pivot / adj. & 0.271 / 0.933 & 0.378 / 0.797 & 0.274 / 0.931 \\
    \bottomrule
  \end{tabular}
\end{table}

\paragraph{Class weighting increases the rate.} The connectivity targets are strongly imbalanced, with positive rates of 0.932 for adjacency and 0.272 for pivots, and up-weighting the minority class is a common remedy~\cite{elkan2001foundations}. To test its effect, we trained the independent connectivity heads from the Stage-1 weights with the Stage-2 budget, once with plain binary cross-entropy and once with positive-class weights $w$ (Table~\ref{tab:classweight}), taken without tuning from an earlier class-weighted run. Class weighting increases the connectivity rate by 18.1\%: Adjacent by 119\% and the split symbols by 14\%, far beyond the spread of 0.002\,bpv between three unweighted runs. The ranking quality is unchanged (identical AUC), whereas the ECE becomes 10 and 37 times worse, and the mean predictions shift toward the optimum of the weighted loss~\cite{dalpozzolo2015calibrating}. This prior shift adds $\log w$ to the optimal logit~\cite{saerens2002adjusting}. Subtracting $\log w$ from the logits of the weighted model, without retraining, restores both the calibration and the rate to within 0.6\% on Adjacent and 0.1\% on the split symbols. In this experiment, the ranking is fixed and the extra bits are therefore due to calibration. Supplement~S6 illustrates why the prior shift costs bits while leaving the ranking intact.

\subsection{Execution Time}
\label{sec:time}

\begin{table}[b]
  \centering
  \caption{End-to-end wall-clock time on the 1,000 test meshes (mean, compression / decompression; including file I/O, model loading and CUDA initialization) and time per vertex. Ratios are relative to Draco per vertex. Lower is better.}
  \label{tab:time}
  \small
  \setlength{\tabcolsep}{3pt}
  \begin{tabular}{@{}llccc@{}}
    \toprule
    Codec & Resource & Time & $\mu$s/vertex & Ratio \\
    \midrule
    Draco cl 10 & CPU 1c & 20 / 17\,ms & 2.8 / 2.4 & 1.0 / 1.0$\times$ \\
    MEB & CPU 1c & 15 / 18\,ms & 2.2 / 2.6 & 0.8 / 1.1$\times$ \\
    PMC & CPU 1c & 29 / 15\,ms & 4.1 / 2.1 & 1.5 / 0.9$\times$ \\
    M0 (Peng--Kuo) & CPU 1c & 3.8 / 1.0\,s & 546 / 147 & 193 / 62$\times$ \\
    Ours (M3) & 1 GPU & 31.5 / 28.2\,s & 4,502 / 4,033 & 1,594 / 1,697$\times$ \\
    \bottomrule
  \end{tabular}
\end{table}

\paragraph{Measured cost.} The single-rate codecs process a mesh in milliseconds, the octree codecs in seconds (Table~\ref{tab:time}). Per vertex, our codec is about $1{,}594\times$ slower than Draco in compression and $1{,}697\times$ slower in decompression, and about $8\times$ and $27\times$ slower than Peng--Kuo. The median time grows from 3.4\,s / 3.2\,s for meshes below 1,000 vertices to 142\,s / 127\,s for meshes with 20,000 vertices or more, almost linearly in the number of vertices, and M3 takes about $2.3\times$ as long as M1 (a ratio measured on shared GPUs) because the autoregressive connectivity model runs once per neighbor; Supplement~S2 gives the times of all five codecs by size bin. Encoder and decoder both evaluate the networks once per octree node, so the cost is symmetric, unlike Peng--Kuo, whose decoder is much cheaper; consecutive nodes cannot simply be batched, because the visiting order depends on $G$, which every decoded split updates (Section~\ref{sec:limitations}). Our codec uses one GPU and one CPU core, the baselines one CPU core.

\section{Discussion and Conclusion}
\label{sec:conclusion}

\subsection{Scope and Limitations}
\label{sec:limitations}

Our codec targets a different design point than single-rate codecs: Draco, MEB and PMC optimize throughput at a single resolution, whereas our goal is to represent the same quantized mesh in the fewest bits while allowing any prefix of one bitstream to be decoded into a coarser level of detail. It therefore suits settings in which storage or cumulative transmitted volume matters more than coding speed, such as archiving large 3D asset collections and progressive or level-of-detail delivery. Within this scope, six limitations remain. First, both encoder and decoder require a GPU and per-node inference makes coding orders of magnitude slower than single-rate coding; batched inference would require a level-synchronous traversal and bit-exact batched evaluation, which we leave to future work. Second, a bitstream can be decoded only on the type of device that encoded it. Encoding is deterministic on one device, but across four GPU models and three CPUs the streams differed in their bytes except between the two Intel CPUs (Supplement~S9). Third, the advantage over PMC is not uniform: at 12 bits PMC is more compact on three of the four benchmark meshes and, with side information included, on four of the seven individual large meshes, and above 20,000 vertices the two codecs are on par, so our margin comes mostly from small meshes and coarse levels. Our comparisons give every codec the same quantized mesh with coincident vertices merged; an application that must keep them apart, as MEB and PMC do, would have to code their multiplicity as well. Fourth, progressive decoding was measured on twelve meshes only, and the visiting order is not optimized for intermediate distortion, so a prefix can need up to 28\% more bits than a separate encode at 7 bits; it also depends on when spurious faces are removed, an issue of recovering faces from the adjacency graph that we discuss in Appendix~\ref{sec:app_prefix}. Fifth, the context our predictors read is a design choice we did not optimize. Neighbor tokens from the decoder-known octree front code the geometry about an eighth more compactly (Section~\ref{sec:ablation}), so a more compact codec of the same kind is likely to exist. Finally, a learned lossless octree mesh codec, OctMesh~\cite{feng2026octmesh}, appeared concurrently; a direct comparison under a common protocol is left for future work.

\subsection{Conclusion}

We showed that the rate gap between the octree coder of Peng and Kuo and single-rate codecs lies largely in the probability model. Transformer predictions computed from the shared adjacency graph, together with joint coding of the symbols of each octree node, reduce the mean per-mesh rate on 1,000 test meshes from 22.89 to 9.36\,bpv with bit-identical reconstructions, and coding the symbols of a cell jointly reduces the total coded size by 18.0\% relative to the best independent mode, against less than 1\% for the same fine-tuning budget. With the ranking fixed, the coded rate follows calibration: subtracting a class-weighted model's prior shift from its logits removes the extra bits, which argues for plain cross-entropy. Batched, device-independent inference and a deliberate choice of context are the next steps toward practical learned progressive mesh coding.

\section*{AI Use Declaration}
The authors used Anthropic's Claude (Claude Code, 21--26 November 2026) while preparing this work: to draft and revise the manuscript text, to write the analysis and plotting scripts, and to orchestrate and monitor the training and evaluation runs of Section~\ref{sec:experiments}. The research question, the codec, the experimental design and all methodological and presentational decisions are the authors' own; the authors checked every reported number against the stored output of the evaluation code, reviewed all AI-assisted text and figures, and take full responsibility for the content of this article.

\bibliographystyle{eg-alpha-doi}
\bibliography{refs}

\newcommand{\etalchar}[1]{$^{#1}$}
\begin{thebibliography}{\uppercase{vdOKV{\etalchar{*}}16}}

\bibitem[AD01a]{alliez2001progressive}
\textsc{Alliez P., Desbrun M.}:
\newblock Progressive compression for lossless transmission of triangle meshes.
\newblock In \emph{Proceedings of SIGGRAPH} (2001), pp.~195--202.
\newblock \href {https://doi.org/10.1145/383259.383281}
  {\path{doi:10.1145/383259.383281}}.

\bibitem[AD01b]{alliez2001valence}
\textsc{Alliez P., Desbrun M.}:
\newblock {Valence-Driven} connectivity encoding for {3D} meshes.
\newblock \emph{Computer Graphics Forum 20}, 3 (2001), 480--489.
\newblock \href {https://doi.org/10.1111/1467-8659.00541}
  {\path{doi:10.1111/1467-8659.00541}}.

\bibitem[{All}24]{aomedia2024pmc}
\textsc{{Alliance for Open Media Volumetric Visual Media Working Group}}:
\newblock Polygonal mesh coding ({PMC}) reference software, v18.0b, 2024.

\bibitem[Bj{\o}01]{bjontegaard2001calculation}
\textsc{Bj{\o}ntegaard G.}:
\newblock \emph{Calculation of average {PSNR} differences between {RD}-curves}.
\newblock Tech. Rep. VCEG-M33, ITU-T SG16 Q.6 Video Coding Experts Group
  (VCEG), 2001.

\bibitem[BKH16]{ba2016layer}
\textsc{Ba J., Kiros J., Hinton G.~E.}:
\newblock Layer normalization.
\newblock arXiv preprint arXiv:1607.06450, 2016.
\newblock \href {http://arxiv.org/abs/1607.06450} {\path{arXiv:1607.06450}}.

\bibitem[BLS17]{balle2017end}
\textsc{Ball{\'e} J., Laparra V., Simoncelli E.~P.}:
\newblock End-to-end optimized image compression.
\newblock In \emph{International Conference on Learning Representations (ICLR)}
  (2017).

\bibitem[BLW{\etalchar{*}}20]{biswas2020muscle}
\textsc{Biswas S., Liu J., Wong K., Wang S.-L., Urtasun R.}:
\newblock {MuSCLE:} multi sweep compression of {LiDAR} using deep entropy
  models.
\newblock In \emph{Advances in Neural Information Processing Systems (NeurIPS)}
  (2020).

\bibitem[BMS{\etalchar{*}}18]{balle2018variational}
\textsc{Ball{\'e} J., Minnen D.~C., Singh S., Hwang S.~J., Johnston N.}:
\newblock Variational image compression with a scale hyperprior.
\newblock In \emph{International Conference on Learning Representations (ICLR)}
  (2018).

\bibitem[CCC{\etalchar{*}}08]{cignoni2008meshlab}
\textsc{Cignoni P., Callieri M., Corsini M., Dellepiane M., Ganovelli F.,
  Ranzuglia G.}:
\newblock {MeshLab:} an {Open-Source} mesh processing tool.
\newblock In \emph{Eurographics Italian Chapter Conference} (2008).
\newblock \href
  {https://doi.org/10.2312/LocalChapterEvents/ItalChap/ItalianChapConf2008/129-136}
  {\path{doi:10.2312/LocalChapterEvents/ItalChap/ItalianChapConf2008/129-136}}.

\bibitem[CJLR22]{choi2022overview}
\textsc{Choi Y., Jeong J.-B., Lee S., Ryu E.-S.}:
\newblock Overview of the video-based dynamic mesh coding {(V-DMC)} standard
  work.
\newblock In \emph{International Conference on Information and Communication
  Technology Convergence (ICTC)} (2022), pp.~578--581.
\newblock \href {https://doi.org/10.1109/ICTC55196.2022.9952734}
  {\path{doi:10.1109/ICTC55196.2022.9952734}}.

\bibitem[CKAJ23]{chen2023neural}
\textsc{Chen Y.-C., Kim V., Aigerman N., Jacobson A.}:
\newblock Neural progressive meshes.
\newblock In \emph{ACM SIGGRAPH Conference Proceedings} (2023), pp.~1--9.
\newblock \href {https://doi.org/10.1145/3588432.3591531}
  {\path{doi:10.1145/3588432.3591531}}.

\bibitem[CLF{\etalchar{*}}23]{cui2023octformer}
\textsc{Cui M.-Y., Long J., Feng M.-J., Li B., Huang K.}:
\newblock {OctFormer:} efficient {Octree-Based} {Transformer} for point cloud
  compression with local enhancement.
\newblock In \emph{AAAI Conference on Artificial Intelligence} (2023),
  pp.~470--478.
\newblock \href {https://doi.org/10.1609/aaai.v37i1.25121}
  {\path{doi:10.1609/aaai.v37i1.25121}}.

\bibitem[CRS98]{cignoni1998metro}
\textsc{Cignoni P., Rocchini C., Scopigno R.}:
\newblock {Metro:} measuring error on simplified surfaces.
\newblock \emph{Computer Graphics Forum 17}, 2 (1998), 167--174.
\newblock \href {https://doi.org/10.1111/1467-8659.00236}
  {\path{doi:10.1111/1467-8659.00236}}.

\bibitem[DCLT19]{devlin2019bert}
\textsc{Devlin J., Chang M.-W., Lee K., Toutanova K.}:
\newblock {BERT}: Pre-training of deep bidirectional transformers for language
  understanding.
\newblock In \emph{Proceedings of the Conference of the North American Chapter
  of the Association for Computational Linguistics (NAACL-HLT)} (2019),
  pp.~4171--4186.

\bibitem[Dee95]{deering1995geometry}
\textsc{Deering M.}:
\newblock Geometry compression.
\newblock In \emph{Proceedings of SIGGRAPH} (1995), pp.~13--20.
\newblock \href {https://doi.org/10.1145/218380.218391}
  {\path{doi:10.1145/218380.218391}}.

\bibitem[DJCM09]{du2009out}
\textsc{Du Z., Jaromersky P., Chiang Y.-J., Memon N.}:
\newblock {Out-of-Core} progressive lossless compression and selective
  decompression of large triangle meshes.
\newblock In \emph{Data Compression Conference (DCC)} (2009), pp.~420--429.
\newblock \href {https://doi.org/10.1109/DCC.2009.73}
  {\path{doi:10.1109/DCC.2009.73}}.

\bibitem[DPCJB15]{dalpozzolo2015calibrating}
\textsc{Dal~Pozzolo A., Caelen O., Johnson R.~A., Bontempi G.}:
\newblock Calibrating probability with undersampling for unbalanced
  classification.
\newblock In \emph{IEEE Symposium Series on Computational Intelligence (SSCI)}
  (2015), pp.~159--166.
\newblock \href {https://doi.org/10.1109/SSCI.2015.33}
  {\path{doi:10.1109/SSCI.2015.33}}.

\bibitem[Elk01]{elkan2001foundations}
\textsc{Elkan C.}:
\newblock The foundations of cost-sensitive learning.
\newblock In \emph{Proceedings of the International Joint Conference on
  Artificial Intelligence (IJCAI)} (2001), pp.~973--978.

\bibitem[Faw06]{fawcett2006introduction}
\textsc{Fawcett T.}:
\newblock An introduction to {ROC} analysis.
\newblock \emph{Pattern Recognition Letters 27}, 8 (2006), 861--874.
\newblock \href {https://doi.org/10.1016/j.patrec.2005.10.010}
  {\path{doi:10.1016/j.patrec.2005.10.010}}.

\bibitem[FLS{\etalchar{*}}22]{fu2022octattention}
\textsc{Fu C., Li G., Song R., Gao W., Liu S.}:
\newblock {OctAttention:} octree-based large-scale contexts model for point
  cloud compression.
\newblock In \emph{AAAI Conference on Artificial Intelligence} (2022),
  pp.~625--633.
\newblock \href {https://doi.org/10.1609/aaai.v36i1.19942}
  {\path{doi:10.1609/aaai.v36i1.19942}}.

\bibitem[FSZ{\etalchar{*}}26]{feng2026octmesh}
\textsc{Feng S.-Y., Sheng X.-H., Zhu L.-Y., Fu C.-Y., Wang S.-Q.}:
\newblock {OctMesh:} a unified {Octree-Hierarchical} framework for lossless
  triangle mesh compression.
\newblock arXiv preprint arXiv:2610.04281, 2026.
\newblock \href {http://arxiv.org/abs/2610.04281} {\path{arXiv:2610.04281}}.

\bibitem[GD02]{gandoin2002progressive}
\textsc{Gandoin P.-M., Devillers O.}:
\newblock Progressive lossless compression of arbitrary simplicial complexes.
\newblock \emph{ACM Transactions on Graphics} (2002), 372--379.
\newblock \href {https://doi.org/10.1145/566570.566591}
  {\path{doi:10.1145/566570.566591}}.

\bibitem[GNK{\etalchar{*}}20]{graziosi2020overview}
\textsc{Graziosi D., Nakagami O., Kuma S., Zaghetto A., Suzuki T., Tabatabai
  A.}:
\newblock An overview of ongoing point cloud compression standardization
  activities: video-based {(V-PCC)} and geometry-based {(G-PCC)}.
\newblock \emph{APSIPA Transactions on Signal and Information Processing 9}, 1
  (2020), 13.
\newblock \href {https://doi.org/10.1017/ATSIP.2020.12}
  {\path{doi:10.1017/ATSIP.2020.12}}.

\bibitem[{Goo}24]{draco2024}
\textsc{{Google}}:
\newblock Draco 3d data compression, version 1.5.7.
\newblock https://github.com/google/draco, 2024.

\bibitem[GPSW17]{guo2017calibration}
\textsc{Guo C., Pleiss G., Sun Y., Weinberger K.~Q.}:
\newblock On calibration of modern neural networks.
\newblock In \emph{International Conference on Machine Learning (ICML)} (2017),
  pp.~1321--1330.

\bibitem[GS98]{gumhold1998real}
\textsc{Gumhold S., Stra{\ss}er W.}:
\newblock Real time compression of triangle mesh connectivity.
\newblock In \emph{Proceedings of SIGGRAPH} (1998), pp.~133--140.
\newblock \href {https://doi.org/10.1145/280814.280836}
  {\path{doi:10.1145/280814.280836}}.

\bibitem[Hop96]{hoppe1996progressive}
\textsc{Hoppe H.}:
\newblock Progressive meshes.
\newblock In \emph{Proceedings of SIGGRAPH} (1996), pp.~99--108.
\newblock \href {https://doi.org/10.1145/237170.237216}
  {\path{doi:10.1145/237170.237216}}.

\bibitem[HPKG06]{huang2006octree}
\textsc{Huang Y., Peng J.-L., Kuo C.-C.~J., Gopi M.}:
\newblock {Octree-Based} progressive geometry coding of point clouds.
\newblock In \emph{Eurographics Symposium on Point-Based Graphics} (2006),
  pp.~103--110.
\newblock \href {https://doi.org/10.2312/SPBG/SPBG06/103-110}
  {\path{doi:10.2312/SPBG/SPBG06/103-110}}.

\bibitem[HWW{\etalchar{*}}20]{huang2020octsqueeze}
\textsc{Huang L., Wang S.-L., Wong K., Liu J., Urtasun R.}:
\newblock {OctSqueeze:} {Octree-Structured} entropy model for {LiDAR}
  compression.
\newblock In \emph{IEEE/CVF Conference on Computer Vision and Pattern
  Recognition (CVPR)} (2020), pp.~1310--1320.
\newblock \href {https://doi.org/10.1109/cvpr42600.2020.00139}
  {\path{doi:10.1109/cvpr42600.2020.00139}}.

\bibitem[IA02]{isenburg2002compressing}
\textsc{Isenburg M., Alliez P.}:
\newblock Compressing polygon mesh geometry with parallelogram prediction.
\newblock In \emph{IEEE Visualization} (2002), pp.~141--146.

\bibitem[{ISO}26]{iso23090-29}
\textsc{{ISO/IEC}}:
\newblock {ISO/IEC} 23090-29: Information technology --- coded representation
  of immersive media --- part 29: Video-based dynamic mesh coding.
\newblock International Standard, 2026.

\bibitem[JZX{\etalchar{*}}24]{jin2024ecm}
\textsc{Jin Y., Zhu Z.-Y., Xu T., Lin Y., Wang Y.}:
\newblock {ECM-OPCC:} efficient context model for {Octree-Based} point cloud
  compression.
\newblock In \emph{IEEE International Conference on Acoustics, Speech and
  Signal Processing (ICASSP)} (2024), pp.~7985--7989.
\newblock \href {https://doi.org/10.1109/ICASSP48485.2024.10446374}
  {\path{doi:10.1109/ICASSP48485.2024.10446374}}.

\bibitem[KG00]{karni2000spectral}
\textsc{Karni Z., Gotsman C.}:
\newblock Spectral compression of mesh geometry.
\newblock In \emph{Proceedings of SIGGRAPH} (2000), pp.~279--286.
\newblock \href {https://doi.org/10.1145/344779.344924}
  {\path{doi:10.1145/344779.344924}}.

\bibitem[KPRW05]{kalberer2005freelence}
\textsc{K{\"a}lberer F., Polthier K., Reitebuch U., Wardetzky M.}:
\newblock {FreeLence} - coding with free valences.
\newblock \emph{Computer Graphics Forum 24}, 3 (2005), 469--478.
\newblock \href {https://doi.org/10.1111/j.1467-8659.2005.00872.x}
  {\path{doi:10.1111/j.1467-8659.2005.00872.x}}.

\bibitem[KSS00]{khodakovsky2000progressive}
\textsc{Khodakovsky A., Schr{\"o}der P., Sweldens W.}:
\newblock Progressive geometry compression.
\newblock In \emph{Proceedings of SIGGRAPH} (2000), pp.~271--278.
\newblock \href {https://doi.org/10.1145/344779.344922}
  {\path{doi:10.1145/344779.344922}}.

\bibitem[LAD02]{lee2002angle}
\textsc{Lee H., Alliez P., Desbrun M.}:
\newblock {Angle-Analyzer:} a {Triangle-Quad} mesh codec.
\newblock \emph{Computer Graphics Forum 21}, 3 (2002), 383--392.
\newblock \href {https://doi.org/10.1111/1467-8659.t01-1-00598}
  {\path{doi:10.1111/1467-8659.t01-1-00598}}.

\bibitem[LGG{\etalchar{*}}17]{lin2017focal}
\textsc{Lin T.-Y., Goyal P., Girshick R.~B., He K., Doll{\'a}r P.}:
\newblock Focal loss for dense object detection.
\newblock In \emph{IEEE International Conference on Computer Vision (ICCV)}
  (2017), pp.~2999--3007.
\newblock \href {https://doi.org/10.1109/ICCV.2017.324}
  {\path{doi:10.1109/ICCV.2017.324}}.

\bibitem[MAT{\etalchar{*}}18]{mentzer2018conditional}
\textsc{Mentzer F., Agustsson E., Tschannen M., Timofte R., van Gool L.}:
\newblock Conditional probability models for deep image compression.
\newblock In \emph{IEEE/CVF Conference on Computer Vision and Pattern
  Recognition (CVPR)} (2018), pp.~4394--4402.
\newblock \href {https://doi.org/10.1109/cvpr.2018.00462}
  {\path{doi:10.1109/cvpr.2018.00462}}.

\bibitem[MBT18]{minnen2018joint}
\textsc{Minnen D.~C., Ball{\'e} J., Toderici G.}:
\newblock Joint autoregressive and hierarchical priors for learned image
  compression.
\newblock In \emph{Advances in Neural Information Processing Systems (NeurIPS)}
  (2018), pp.~10794--10803.

\bibitem[MHW22]{mao2022learning}
\textsc{Mao Y., Hu Y., Wang Y.}:
\newblock Learning to predict on {Octree} for scalable point cloud geometry
  coding.
\newblock In \emph{IEEE International Conference on Multimedia Information
  Processing and Retrieval (MIPR)} (2022), pp.~96--102.
\newblock \href {https://doi.org/10.1109/MIPR54900.2022.00024}
  {\path{doi:10.1109/MIPR54900.2022.00024}}.

\bibitem[MLDH15]{maglo2015mesh}
\textsc{Maglo A., Lavou{\'e} G., Dupont F., Hudelot C.}:
\newblock {3D} mesh compression: Survey, comparisons, and emerging trends.
\newblock \emph{ACM Computing Surveys 47}, 3 (2015), 1--41.
\newblock \href {https://doi.org/10.1145/2693443} {\path{doi:10.1145/2693443}}.

\bibitem[MNA{\etalchar{*}}18]{micikevicius2018mixed}
\textsc{Micikevicius P., Narang S., Alben J., Diamos G., Elsen E., Garcia D.,
  Ginsburg B., Houston M., Kuchaiev O., Venkatesh G., Wu H.}:
\newblock Mixed precision training.
\newblock In \emph{International Conference on Learning Representations (ICLR)}
  (2018).

\bibitem[MSW03]{marpe2003context}
\textsc{Marpe D., Schwarz H., Wiegand T.}:
\newblock Context-based adaptive binary arithmetic coding in the {H.264/AVC}
  video compression standard.
\newblock \emph{IEEE Transactions on Circuits and Systems for Video Technology
  13}, 7 (2003), 620--636.
\newblock \href {https://doi.org/10.1109/TCSVT.2003.815173}
  {\path{doi:10.1109/TCSVT.2003.815173}}.

\bibitem[MZP09]{mamou2009tfan}
\textsc{Mamou K., Zaharia T., Pr{\^e}teux F.}:
\newblock {TFAN:} a low complexity {3D} mesh compression algorithm.
\newblock \emph{Computer Animation and Virtual Worlds 20}, 2-3 (2009),
  343--354.
\newblock \href {https://doi.org/10.1002/cav.319} {\path{doi:10.1002/cav.319}}.

\bibitem[NGEB20]{nash2020polygen}
\textsc{Nash C., Ganin Y., Eslami S.~A., Battaglia P.}:
\newblock {PolyGen:} an autoregressive generative model of {3D} meshes.
\newblock In \emph{International Conference on Machine Learning (ICML)} (2020),
  pp.~7220--7229.

\bibitem[NQVD21]{nguyen2021lossless}
\textsc{Nguyen D.~T., Quach M., Valenzise G., Duhamel P.}:
\newblock Lossless coding of point cloud geometry using a deep generative
  model.
\newblock \emph{IEEE Transactions on Circuits and Systems for Video Technology
  31}, 12 (2021), 4617--4629.
\newblock \href {https://doi.org/10.1109/tcsvt.2021.3100279}
  {\path{doi:10.1109/tcsvt.2021.3100279}}.

\bibitem[{NVI}25]{nvidia2025cudagraphs}
\textsc{{NVIDIA}}:
\newblock {CUDA} {C++} programming guide, section ``{CUDA} graphs''.
\newblock https://docs.nvidia.com/cuda/cuda-c-programming-guide/, 2025.

\bibitem[PGM{\etalchar{*}}19]{paszke2019pytorch}
\textsc{Paszke A., Gross S., Massa F., Lerer A., Bradbury J., Chanan G.,
  Killeen T., Lin Z.-M., Gimelshein N., Antiga L., Desmaison A., K{\"o}pf A.,
  Yang E.~Z., DeVito Z., Raison M., Tejani A., Chilamkurthy S., Steiner B.,
  Fang L., Bai J.-J., Chintala S.}:
\newblock {PyTorch:} an imperative style, {High-Performance} deep learning
  library.
\newblock In \emph{Advances in Neural Information Processing Systems (NeurIPS)}
  (2019), pp.~8026--8037.

\bibitem[PK05]{peng2005geometry}
\textsc{Peng J., Kuo C.-C.~J.}:
\newblock Geometry-guided progressive lossless {3D} mesh coding with octree
  {(OT)} decomposition.
\newblock \emph{ACM Transactions on Graphics 24}, 3 (2005), 609--616.
\newblock \href {https://doi.org/10.1145/1073204.1073237}
  {\path{doi:10.1145/1073204.1073237}}.

\bibitem[PR00]{pajarola2000compressed}
\textsc{Pajarola R., Rossignac J.}:
\newblock Compressed progressive meshes.
\newblock \emph{IEEE Transactions on Visualization and Computer Graphics 6}, 1
  (2000), 79--93.
\newblock \href {https://doi.org/10.1109/2945.841122}
  {\path{doi:10.1109/2945.841122}}.

\bibitem[QLX21]{que2021voxelcontext}
\textsc{Que Z., Lu G.~S., Xu D.}:
\newblock {VoxelContext-Net:} an {Octree} based framework for point cloud
  compression.
\newblock In \emph{IEEE/CVF Conference on Computer Vision and Pattern
  Recognition (CVPR)} (2021), pp.~6038--6047.
\newblock \href {https://doi.org/10.1109/cvpr46437.2021.00598}
  {\path{doi:10.1109/cvpr46437.2021.00598}}.

\bibitem[RHLW25]{ren2025neural}
\textsc{Ren S.-Y., Hou J.-H., Lin W.-Y., Wang W.}:
\newblock Neural compression for {3D} geometry sets.
\newblock In \emph{IEEE/CVF International Conference on Computer Vision (ICCV)}
  (2025), pp.~25294--25304.
\newblock \href {https://doi.org/10.1109/iccv51701.2025.02346}
  {\path{doi:10.1109/iccv51701.2025.02346}}.

\bibitem[Ros99]{rossignac1999edgebreaker}
\textsc{Rossignac J.}:
\newblock {Edgebreaker:} connectivity compression for triangle meshes.
\newblock \emph{IEEE Transactions on Visualization and Computer Graphics 5}, 1
  (1999), 47--61.
\newblock \href {https://doi.org/10.1109/2945.764870}
  {\path{doi:10.1109/2945.764870}}.

\bibitem[SAA{\etalchar{*}}24]{siddiqui2024meshgpt}
\textsc{Siddiqui Y., Alliegro A., Artemov A., Tommasi T., Sirigatti D., Rosov
  V., Dai A., Niessner M.}:
\newblock {MeshGPT:} generating triangle meshes with {Decoder-Only}
  {Transformers}.
\newblock In \emph{IEEE/CVF Conference on Computer Vision and Pattern
  Recognition (CVPR)} (2024), pp.~19615--19625.
\newblock \href {https://doi.org/10.1109/CVPR52733.2024.01855}
  {\path{doi:10.1109/CVPR52733.2024.01855}}.

\bibitem[SFLL23]{song2023efficient}
\textsc{Song R., Fu C., Liu S., Li G.}:
\newblock Efficient hierarchical entropy model for learned point cloud
  compression.
\newblock In \emph{IEEE/CVF Conference on Computer Vision and Pattern
  Recognition (CVPR)} (2023), pp.~14368--14377.
\newblock \href {https://doi.org/10.1109/CVPR52729.2023.01381}
  {\path{doi:10.1109/CVPR52729.2023.01381}}.

\bibitem[Sha48]{shannon1948mathematical}
\textsc{Shannon C.~E.}:
\newblock A mathematical theory of communication.
\newblock \emph{Bell System Technical Journal 27}, 3 (1948), 379--423.
\newblock \href {https://doi.org/10.1002/j.1538-7305.1948.tb01338.x}
  {\path{doi:10.1002/j.1538-7305.1948.tb01338.x}}.

\bibitem[SI01]{isenburg2001spirale}
\textsc{Snoeyink J.~S., Isenburg M.}:
\newblock {Spirale} {Reversi:} reverse decoding of the {Edgebreaker} encoding.
\newblock In \emph{Canadian Conference on Computational Geometry (CCCG)}
  (2001).

\bibitem[SLD02]{saerens2002adjusting}
\textsc{Saerens M., Latinne P., Decaestecker C.}:
\newblock Adjusting the outputs of a classifier to new a priori probabilities:
  A simple procedure.
\newblock \emph{Neural Computation 14}, 1 (2002), 21--41.
\newblock \href {https://doi.org/10.1162/089976602753284446}
  {\path{doi:10.1162/089976602753284446}}.

\bibitem[SPB{\etalchar{*}}19]{schwarz2019emerging}
\textsc{Schwarz S., Preda M., Baroncini V., Budagavi M., C{\'e}sar P., Chou
  P.~A., Cohen R.~A., Krivoku{\'c}a M., Lasserre S., Li Z., Llach J., Mammou
  K., Mekuria R., Nakagami O., Siahaan E., Tabatabai A., Tourapis A.,
  Zakharchenko V.}:
\newblock Emerging {MPEG} standards for point cloud compression.
\newblock \emph{IEEE Journal on Emerging and Selected Topics in Circuits and
  Systems 9}, 1 (2019), 133--148.
\newblock \href {https://doi.org/10.1109/JETCAS.2018.2885981}
  {\path{doi:10.1109/JETCAS.2018.2885981}}.

\bibitem[SVI{\etalchar{*}}16]{szegedy2016rethinking}
\textsc{Szegedy C., Vanhoucke V., Ioffe S., Shlens J., Wojna Z.}:
\newblock Rethinking the inception architecture for computer vision.
\newblock In \emph{IEEE Conference on Computer Vision and Pattern Recognition
  (CVPR)} (2016), pp.~2818--2826.
\newblock \href {https://doi.org/10.1109/cvpr.2016.308}
  {\path{doi:10.1109/cvpr.2016.308}}.

\bibitem[TGHL98]{taubin1998progressive}
\textsc{Taubin G., Gu{\'e}ziec A., Horn W.~P., Lazarus F.}:
\newblock Progressive forest split compression.
\newblock In \emph{Proceedings of SIGGRAPH} (1998), pp.~123--132.
\newblock \href {https://doi.org/10.1145/280814.280834}
  {\path{doi:10.1145/280814.280834}}.

\bibitem[TOF{\etalchar{*}}17]{tian2017geometric}
\textsc{Tian D., Ochimizu H., Feng C., Cohen R.~A., Vetro A.}:
\newblock Geometric distortion metrics for point cloud compression.
\newblock In \emph{IEEE International Conference on Image Processing (ICIP)}
  (2017), pp.~3460--3464.
\newblock \href {https://doi.org/10.1109/ICIP.2017.8296925}
  {\path{doi:10.1109/ICIP.2017.8296925}}.

\bibitem[TR98]{taubin1998geometric}
\textsc{Taubin G., Rossignac J.}:
\newblock Geometric compression through topological surgery.
\newblock \emph{ACM Transactions on Graphics 17}, 2 (1998), 84--115.
\newblock \href {https://doi.org/10.1145/274363.274365}
  {\path{doi:10.1145/274363.274365}}.

\bibitem[VCP09]{valette2009progressive}
\textsc{Valette S., Chaine R., Prost R.}:
\newblock Progressive lossless mesh compression via incremental parametric
  refinement.
\newblock \emph{Computer Graphics Forum 28}, 5 (2009), 1301--1310.
\newblock \href {https://doi.org/10.1111/j.1467-8659.2009.01507.x}
  {\path{doi:10.1111/j.1467-8659.2009.01507.x}}.

\bibitem[vdOKV{\etalchar{*}}16]{oord2016conditional}
\textsc{van~den Oord A., Kalchbrenner N., Vinyals O., Espeholt L., Graves A.,
  Kavukcuoglu K.}:
\newblock Conditional image generation with {PixelCNN} decoders.
\newblock In \emph{Advances in Neural Information Processing Systems (NeurIPS)}
  (2016).

\bibitem[VSP{\etalchar{*}}17]{vaswani2017attention}
\textsc{Vaswani A., Shazeer N., Parmar N., Uszkoreit J., Jones L., Gomez A.~N.,
  Kaiser L., Polosukhin I.}:
\newblock Attention is all you need.
\newblock In \emph{Advances in Neural Information Processing Systems (NeurIPS)}
  (2017), pp.~5998--6008.

\bibitem[WDL{\etalchar{*}}23]{wang2023sparse}
\textsc{Wang J.-Q., Ding D., Li Z., Feng X.-X., Cao C., Ma Z.}:
\newblock Sparse {Tensor-Based} multiscale representation for point cloud
  geometry compression.
\newblock \emph{IEEE Transactions on Pattern Analysis and Machine Intelligence
  45}, 7 (2023), 1--18.
\newblock \href {https://doi.org/10.1109/TPAMI.2022.3225816}
  {\path{doi:10.1109/TPAMI.2022.3225816}}.

\bibitem[WNC87]{witten1987arithmetic}
\textsc{Witten I., Neal R.~M., Cleary J.}:
\newblock Arithmetic coding for data compression.
\newblock \emph{Communications of the ACM 30}, 6 (1987), 520--540.
\newblock \href {https://doi.org/10.1145/214762.214771}
  {\path{doi:10.1145/214762.214771}}.

\bibitem[WSK{\etalchar{*}}15]{wu2015shapenets}
\textsc{Wu Z., Song S.-R., Khosla A., Fisher Y., Zhang L., Tang X.-O., Xiao
  J.-X.}:
\newblock {3D} {ShapeNets:} a deep representation for volumetric shapes.
\newblock In \emph{IEEE Conference on Computer Vision and Pattern Recognition
  (CVPR)} (2015), pp.~1912--1920.
\newblock \href {https://doi.org/10.1109/CVPR.2015.7298801}
  {\path{doi:10.1109/CVPR.2015.7298801}}.

\bibitem[WZL{\etalchar{*}}25]{wang2025topnet}
\textsc{Wang X.-J., Zhang Y.-F., Liu T., Liu X.-P., Xu K., Wan J.-W., Guo
  Y.-L., Wang H.-Y.}:
\newblock {TopNet:} {Transformer-Efficient} occupancy prediction network for
  {Octree-Structured} point cloud geometry compression.
\newblock In \emph{IEEE/CVF Conference on Computer Vision and Pattern
  Recognition (CVPR)} (2025), pp.~27305--27314.
\newblock \href {https://doi.org/10.1109/CVPR52734.2025.02543}
  {\path{doi:10.1109/CVPR52734.2025.02543}}.

\bibitem[ZJ16]{zhou2016thingi10k}
\textsc{Zhou Q.-N., Jacobson A.}:
\newblock {Thingi10K:} a dataset of 10,000 {3D-Printing} models.
\newblock arXiv preprint arXiv:1605.04797, 2016.
\newblock \href {http://arxiv.org/abs/1605.04797} {\path{arXiv:1605.04797}}.

\end{thebibliography}

\appendix
\newcommand{\meshimg}[1]{\raisebox{-.5\height}{\includegraphics[height=1.55cm]{figures/render/#1.png}}}
\twocolumn[{%
  \expandafter\def\csname @captype\endcsname{table}%
  \centering
  \caption{Meshes evaluated individually, with the split of our data that contains them and the 12-bit lossless rate of each codec (bpv $\downarrow$, best per mesh in bold; M0 is Peng--Kuo, Ours is M3, both without side information). Benchmark: the four classic meshes of Table~\ref{tab:rate}; test: chosen from the 1,000 test meshes (Section~\ref{sec:rate}); high resolution: meshes in no split.}
  \label{tab:meshes}
  \small
  \setlength{\tabcolsep}{2pt}
  \begin{tabular}{@{}lcccccc@{}}
    \toprule
    & horse & bunny & fandisk & feline & 1146177 & 81111 \\
    & \meshimg{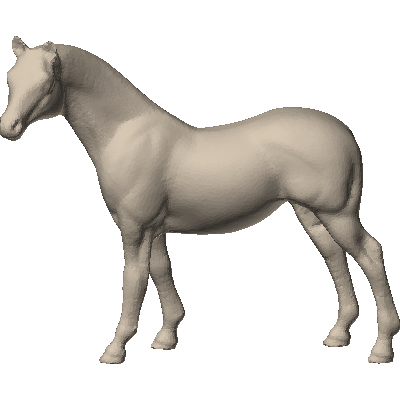} & \meshimg{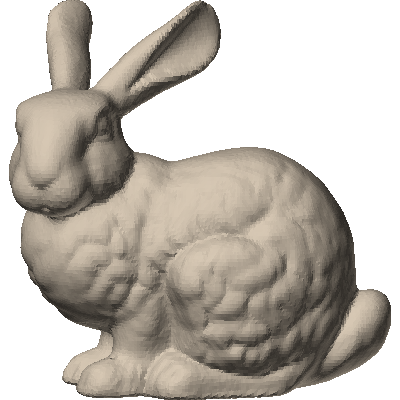} & \meshimg{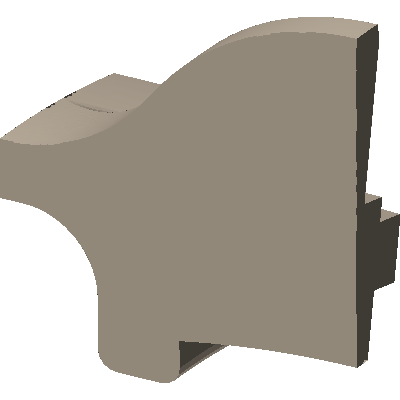} & \meshimg{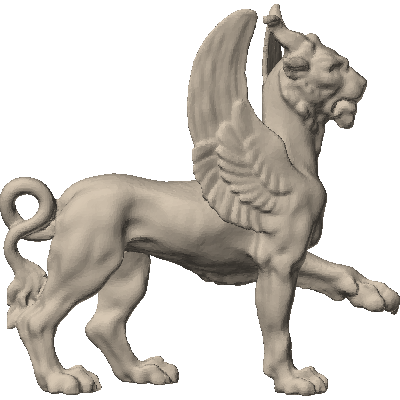} & \meshimg{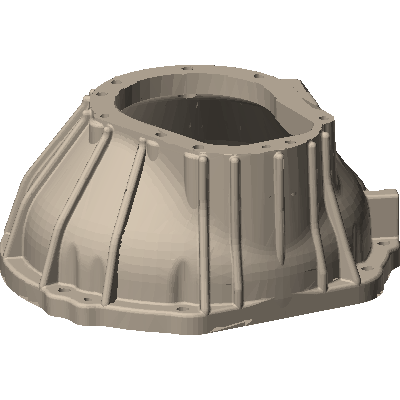} & \meshimg{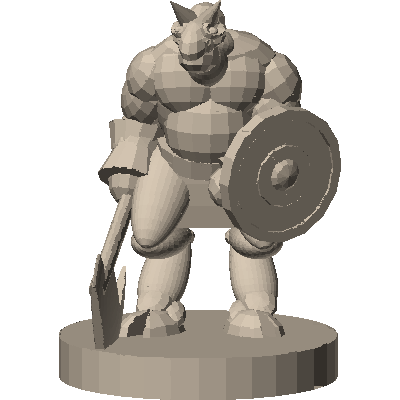} \\
    Source & benchmark & benchmark & benchmark & benchmark & Thingi10K & Thingi10K \\
    Split & test (copy in val.) & test (copy in train) & version in val. & none & test & test \\
    Vertices & 19,851 & 34,834 & 6,475 & 49,864 & 51,203 & 52,597 \\
    Faces & 39,698 & 69,451 & 12,946 & 99,732 & 102,490 & 105,214 \\
    \addlinespace
    Draco & 17.31 & 12.10 & 12.52 & 16.35 & 11.74 & 16.00 \\
    MEB & 17.11 & 13.49 & 14.38 & 16.14 & 15.38 & 16.86 \\
    PMC & 14.82 & \textbf{10.32} & \textbf{9.50} & \textbf{14.37} & 9.78 & 13.78 \\
    M0 & 18.81 & 18.44 & 21.65 & 18.64 & 16.63 & 17.05 \\
    Ours & \textbf{14.43} & 11.11 & 11.42 & 14.55 & \textbf{7.99} & \textbf{12.17} \\
    \midrule
    & bed\_0085 & MaxPlanck & Head & Lucy & Happy Buddha & \\
    & \meshimg{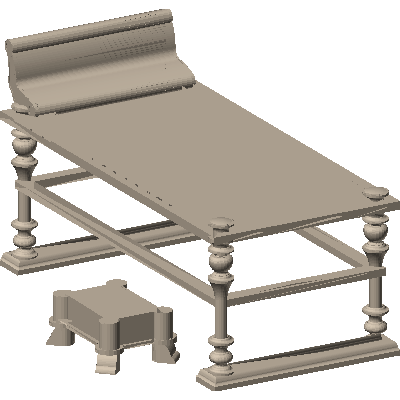} & \meshimg{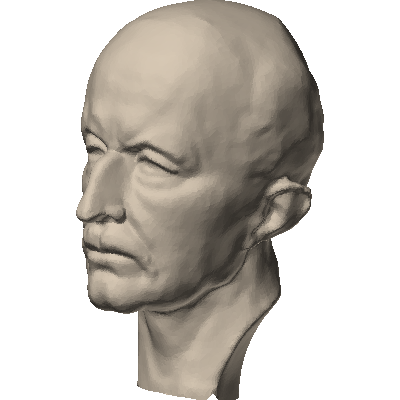} & \meshimg{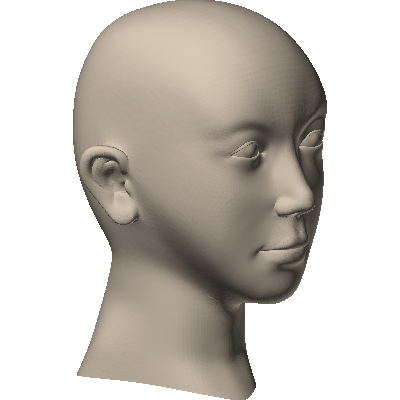} & \meshimg{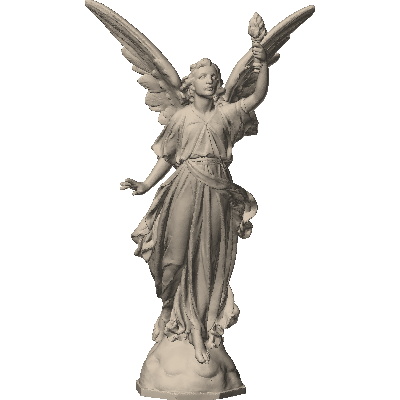} & \meshimg{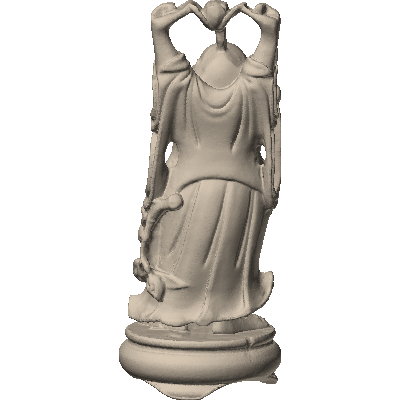} & \\
    Source & ModelNet10 & classic & classic & Stanford & Stanford & \\
    Split & test & test (copy in train) & none & none$^{\ast}$ & none & \\
    Vertices & 38,364 & 25,445 & 95,967 & 262,909 & 543,644 & \\
    Faces & 62,860 & 50,801 & 190,592 & 525,814 & 1,085,634 & \\
    \addlinespace
    Draco & 5.85 & 18.74 & 7.40 & 12.66 & 11.87 & \\
    MEB & 7.51 & 18.23 & 6.22 & 12.30 & 11.91 & \\
    PMC & \textbf{4.50} & \textbf{15.25} & \textbf{5.31} & \textbf{10.36} & 9.78 & \\
    M0 & 13.46 & 20.57 & 14.38 & 14.70 & 12.92 & \\
    Ours & \textbf{4.50} & 15.68 & 7.07 & 11.12 & \textbf{9.07} & \\
    \bottomrule
  \end{tabular}\\[2pt]
  {\footnotesize $^{\ast}$A 12,502-vertex version of Lucy is in the test split.}
  \vspace{\dbltextfloatsep}
}]
\section{Evaluation Meshes}
\label{sec:app_meshes}

\begin{figure*}[h]
  \centering
  \includegraphics[width=\textwidth]{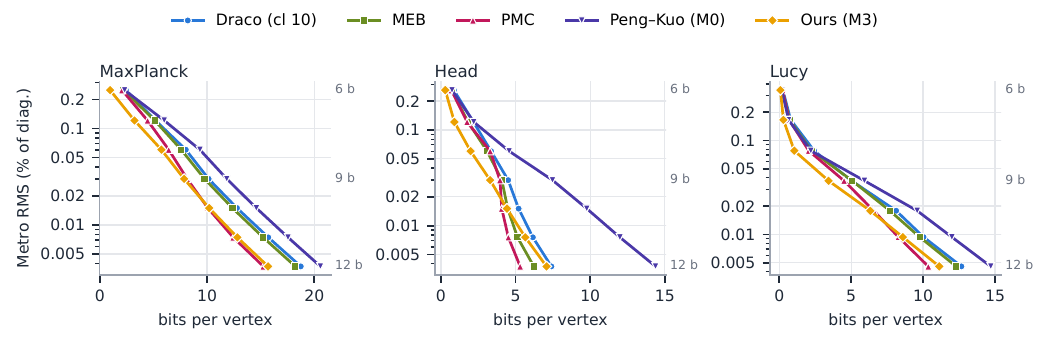}
  \caption{Rate--distortion curves on MaxPlanck, Head and Lucy, as in Figure~\ref{fig:rd}.}
  \label{fig:rd_app}
\end{figure*}

Table~\ref{tab:meshes} shows the meshes evaluated individually in Section~\ref{sec:experiments} and their 12-bit lossless rates. The test meshes are named by their file name in Thingi10K~\cite{zhou2016thingi10k} and ModelNet10~\cite{wu2015shapenets}. Vertex and face counts are those of the codec input, after triangulation and the removal of unreferenced vertices and degenerate faces; they are the denominators of all rates.

\raggedbottom
\section{Prefix Decoding and Spurious Faces}
\label{sec:app_prefix}

\paragraph{Protocol.} For each of the four benchmark meshes and eight Thingi10K test meshes (1,008 to 49,864 vertices), we encoded one 12-bit stream with our codec. The encoder logged the cumulative number of bits written by the six arithmetic coders after every $K=\lfloor 9V/60\rfloor$-th octree node, and the decoder exported its current mesh after the same nodes, which gives about 40 to 50 prefixes per mesh. A prefix is charged these bits divided by the vertex count $V$ of the full mesh, so the last point is the lossless rate; delivering prefixes requires the six streams to be interleaved, for example in per-node chunks; our codec does not implement this interleaving, and we neglect the chunk headers, the few bytes that an arithmetic decoder reads ahead, and the side information (on average 0.62\,bpv at 12 bits, Table~\ref{tab:rate}). Distortion is the Metro RMS distance to the input, measured as in Section~\ref{sec:setup}. The overhead at bit depth $L$ compares the rate at which the prefix curve, interpolated log-linearly between prefixes, reaches the distortion of the separate $L$-bit encode with the rate of that encode. At 6 bits, half of the meshes are already finer at the first prefix, so we report $L=7,\dots,11$; at $L=12$ the prefix is the complete stream, which equals the separate 12-bit encode.

\begin{figure}[!t]
  \centering
  \includegraphics[width=\columnwidth]{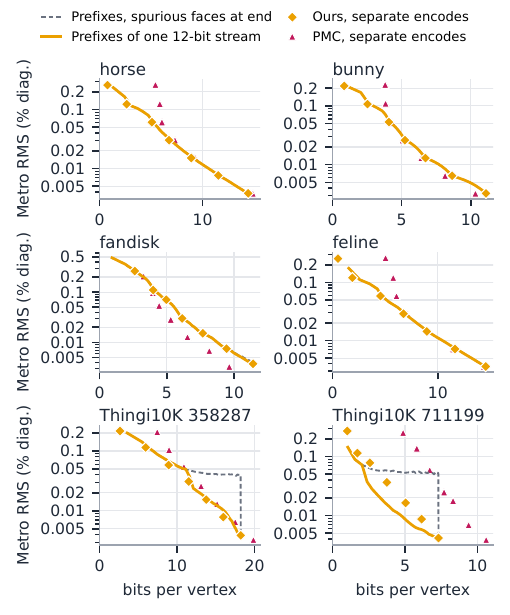}
  \caption{Prefix decoding of one 12-bit stream (lines; Metro RMS versus cumulative bits per vertex of the full mesh) against separate encodes at 6 to 12 bits (markers) on the benchmark meshes and the two test meshes with the largest spurious faces. Solid: spurious faces removed as soon as their three vertices are final (our codec); dashed: removed after the last symbol. The lines coincide on the benchmark meshes.}
  \label{fig:prefix}
\end{figure}

\begin{figure*}[t]
  \centering
  \includegraphics[width=\textwidth]{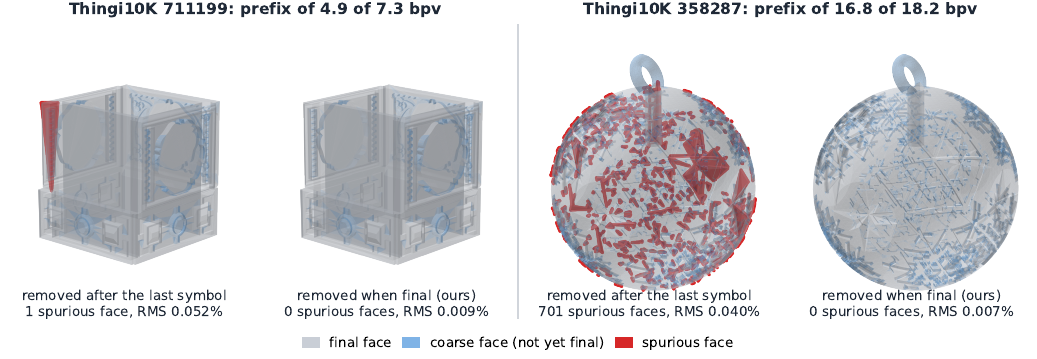}
  \caption{The same prefix of one 12-bit stream decoded with the spurious faces removed after the last symbol and as soon as their three vertices are final (our codec), drawn semi-transparent. Red: spurious faces; blue: coarse faces whose vertices are not yet final; gray: faces of the final mesh. On 711199 a single sliver spans almost two thirds of the cube height; on 358287, 701 spurious faces are visible after 16.8 of the 18.2\,bpv. Removing them as soon as they are final changes only these faces and lowers the Metro RMS distance of the prefix by a factor of about six.}
  \label{fig:prefix_render}
\end{figure*}

\paragraph{Spurious faces.} The face construction recovers faces from the adjacency graph $G$ and cannot distinguish a face from a 3-clique of $G$ that is not one (Figure~\ref{fig:pengkuo}c). Peng and Kuo regard such facets as rare, attribute them to boundary loops of three vertices, and remove them by inserting extra vertices before coding~\cite{peng2005geometry}. They are not rare: at 12 bits they occur in 841 of our 1,000 test meshes and also in closed manifold meshes, where three vertices are pairwise adjacent through different faces (20 on horse, which is closed and manifold). Supplement~S3 gives their count and their side-information cost by mesh size at 12 bits. For progressive decoding, when they are removed matters. A spurious face appears as soon as its three vertices are final, that is, leaf cells, and since leaves are never split again, no later symbol removes it. A decoder that applies the list after the last symbol, as it must if the list indexes the final set of faces, therefore shows every spurious face in every later prefix. On most meshes they are small (edges below 1.1\% of the cube side on horse), but on test mesh 358287 the 1,770 spurious faces cover about 4\% of the surface with edges up to 27\% of the cube side, and on test mesh 711199 a single sliver spanning almost two thirds of the cube height appears after 2.4 of the 7.3\,bpv and stays until the end (Figure~\ref{fig:prefix_render}). Their Metro RMS distance stalls (dashed curves in Figure~\ref{fig:prefix}), and the Hausdorff distance of 711199 stays at 2.0\% of the diagonal until it drops to 0.01\% with the final removal. With this decoder, the median overhead over $L=7,\dots,11$ is $+14.1\%$ on 358287 and $+18.8\%$ on 711199, with up to $+95\%$ at 9 bits.

\paragraph{Removal at finalization.} Our codec therefore indexes the spurious faces in the order in which faces become final during decoding. After each cell subdivision, the new faces whose three vertices are leaf-cell centers are enumerated in the order of their sorted cell keys; the encoder codes the positions of the spurious faces in this order (see the last paragraph), and the decoder removes each of them as soon as it is enumerated. The six streams are unchanged, every final mesh is identical to that of the end-of-decoding removal (1,000 test meshes at 6 to 12 bits), and the side information grows by 22 bits per mesh on average, mostly for coding $N$. The plateaus disappear (solid curves): the median overhead becomes $+4.4\%$ on 358287 and $-27.9\%$ on 711199, whose prefixes now need fewer bits than the separate encodes, and $+0.8\%$ over all twelve meshes. The same choice arises in every progressive coder that recovers faces from a refined vertex-adjacency graph: inserting vertices alters the mesh, and a list of exceptions keeps the mesh but must be indexed so that each exception can be applied when its face becomes final.

\paragraph{Side-information file.} The side-information file of Section~\ref{sec:setup} holds a header of $150+3(L+1)$ bits (189 at $L=12$: bit depth, valence bounds, cube origin and side as 32-bit floats, two flags and the frame origin) and the spurious faces: Elias-gamma codes of the number $N$ of faces created by the face construction and of the number $k$ of spurious ones, followed by Golomb codes of the gaps between the indices of the spurious faces in the order in which the decoder finalizes the $N$ faces, so that it can remove each spurious face as soon as its three vertices are final. Apart from the code of $N$, which removal during decoding requires and which costs 22 bits per mesh on average, this code is within 0.1\% of the enumerative bound $\log_2\binom{N}{k}$ plus the code of $k$. Decoding with this file reproduces the meshes obtained with the previous text-based side information on all 1,000 test meshes at every bit depth from 6 to 12.

\clearpage
\makeatletter
\immediate\write\@auxout{\string\newlabel{PaperLastPage}{{}{\the\numexpr\value{page}-1\relax}{}{}{}}}
\makeatother


\section*{Supplementary material}

# Supplementary Material

## Transformer-Based Joint Entropy Modeling for Progressive Lossless Triangle-Mesh Compression


Jieun Kim[*], Jiwon Lee[*] and Taejung Park[†]

Department of Computer Science, Engineering and Converged Technology
Duksung Women's University, Seoul, Republic of Korea

[*]Equal contribution. [†]Corresponding author: tjpark@duksung.ac.kr


This document gives the data behind numbers that the paper quotes in the text. All values refer to the 1,000 test meshes at 12 bits unless stated otherwise, with the same denominators and side-information accounting as in the paper. The file `splits.csv` lists the split (7,000 training, 2,000 validation, 1,000 test) and the source of every mesh.

## S1. Lossless rate by mesh size

Table S1 gives the mean of per-mesh rates (the statistic of Table 1 of the paper), the median, and the bit-weighted rate (total bits over total vertices) per size bin. Table S2 gives the share of meshes on which our codec is smaller than each single-rate codec, and Figure S1 plots the mean rates.

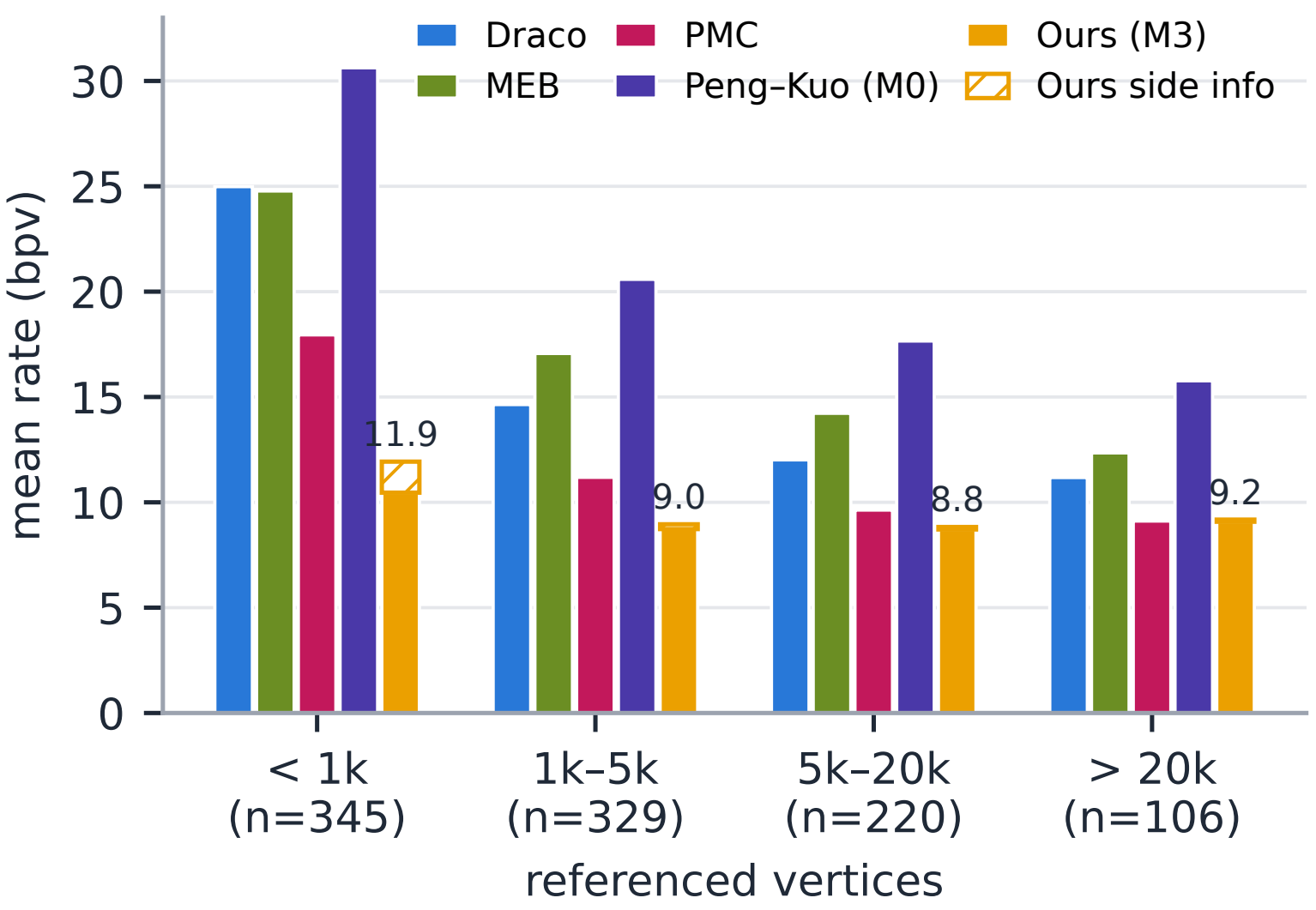


Figure S1: Mean 12-bit lossless rate by mesh size on the 1,000 test meshes. The hatched segment is the side information of our codec (Section 4.1 of the paper), and the numbers give its rate including side information. Draco, MEB and PMC code the same quantized mesh as ours, and their files include their headers; Peng–Kuo is shown without side information.

## S2. Execution time by mesh size

Median wall-clock time per mesh (compression / decompression), one run per test mesh, including file I/O, model loading and CUDA initialization; RTX 4070 and one core of a Xeon E5-2630 v4 for our codec, one core for the others. Every run was checked lossless against the 12-bit mesh.

## S3. Spurious faces

$N$ is the number of faces created by the face construction and $k$ the number of spurious faces among them, at 12 bits; the last column is the mean side-information rate of our codec.

Table S1: 12-bit lossless rate (bpv) by number of referenced vertices. Draco, MEB and PMC: complete files, the smaller of the original 12-bit mesh and the same mesh with coincident grid points merged (Section 4.1 of the paper). Peng–Kuo and Ours: sum of the six streams; “Ours + side info” adds the measured side-information file.

| Vertices ($n$) | Codec | Mean | Median | Bit-weighted |
|---|---|---:|---:|---:|
| <1k (345) | Draco | 24.98 | 23.59 | 20.33 |
| | MEB | 24.78 | 26.44 | 21.96 |
| | PMC | 17.95 | 16.35 | 14.66 |
| | Peng–Kuo (M0) | 30.63 | 32.42 | 26.34 |
| | Ours | 10.46 | 9.94 | 9.46 |
| | Ours + side info | 11.93 | 10.76 | 10.11 |
| 1k–5k (329) | Draco | 14.64 | 14.69 | 13.93 |
| | MEB | 17.06 | 18.02 | 16.30 |
| | PMC | 11.19 | 10.93 | 10.63 |
| | Peng–Kuo (M0) | 20.58 | 23.46 | 19.91 |
| | Ours | 8.73 | 8.35 | 8.55 |
| | Ours + side info | 8.96 | 8.52 | 8.75 |
| 5k–20k (220) | Draco | 12.02 | 11.47 | 11.86 |
| | MEB | 14.23 | 14.53 | 14.01 |
| | PMC | 9.63 | 8.57 | 9.51 |
| | Peng–Kuo (M0) | 17.66 | 19.68 | 17.51 |
| | Ours | 8.71 | 8.00 | 8.78 |
| | Ours + side info | 8.83 | 8.02 | 8.89 |
| >20k (106) | Draco | 11.18 | 10.90 | 10.37 |
| | MEB | 12.35 | 12.15 | 11.46 |
| | PMC | 9.11 | 7.93 | 8.43 |
| | Peng–Kuo (M0) | 15.77 | 17.74 | 14.65 |
| | Ours | 9.08 | 8.56 | 8.41 |
| | Ours + side info | 9.18 | 8.60 | 8.51 |
| all (1000) | Draco | 17.26 | 15.60 | 11.49 |
| | MEB | 18.60 | 18.27 | 13.09 |
| | PMC | 12.96 | 11.64 | 9.18 |
| | Peng–Kuo (M0) | 22.89 | 22.72 | 16.46 |
| | Ours | 9.36 | 8.90 | 8.57 |
| | Ours + side info | 9.98 | 9.26 | 8.70 |

# S4. Coding-mode ablation as mean of per-mesh rates

Table 2 of the paper is bit-weighted. Table S5 gives the same ablation as the mean of per-mesh rates (the statistic of Table 1); M3 is again the smallest mode, and the per-mesh mean of M0 equals the 22.89 bpv of Table 1.

# S5. Training and evaluation details

# S6. Why class weighting costs bits

Figure S2 illustrates the class-weighting result of Section 4.5 and Table 3 of the paper. With a positive-class weight $w$, the optimum of the weighted binary cross-entropy for a record whose positive probability is $p$ is $\hat{q} = wp/(wp + 1 - p)$ instead of $p$ (a). For adjacency ($w = 0.0824$, positive rate 0.932) the optimum is 0.53, and for pivots ($w = 2.932$, positive rate 0.272) it is 0.52. In logit space the weighting adds the same constant $\log w$ to every record (b), so the order of the records, and with it the AUC, is unchanged. The arithmetic coder, however, spends $-\log_2 q$ bits on a symbol of predicted probability $q$, so the shifted probabilities cost bits (c). Subtracting $\log w$ from the logits moves every record back and restores both the calibration and the rate. The measured mean predictions of the weighted model (0.378 for pivots and 0.797 for adjacency) lie between the positive rates and these optima.

Codes that only rank candidates of a given count are invariant to this shift: in an earlier class-weighted run trained from scratch, PivotTuple was almost unchanged while Adjacent grew by 114%. Focal loss (Lin et al., 2017) and label smoothing (Szegedy et al., 2016) also change the training targets; we did not evaluate them and use plain cross-entropy throughout.

Table S2: Share of test meshes on which our codec needs fewer bits at 12 bits.

| Vertices ($n$) | Ours (streams) smaller than | | | Ours + side info smaller than | | |
|---|---|---|---|---|---|---|
| | Draco | MEB | PMC | Draco | MEB | PMC |
| <1k (345) | 100.0% | 99.7% | 97.7% | 100.0% | 99.4% | 97.1% |
| 1k–5k (329) | 99.1% | 99.4% | 87.2% | 99.1% | 99.4% | 84.8% |
| 5k–20k (220) | 96.4% | 97.7% | 70.0% | 96.4% | 97.7% | 68.2% |
| >20k (106) | 91.5% | 94.3% | 56.6% | 90.6% | 94.3% | 54.7% |
| all (1000) | 98.0% | 98.6% | 83.8% | 97.9% | 98.5% | 82.2% |

Table S3: Median end-to-end time per test mesh (compression / decompression).

| Codec | <1k (345) | 1k–5k (329) | 5k–20k (220) | >20k (106) | all (1000) |
|---|---|---|---|---|---|
| Draco cl 10 | 4.0 ms / 3.5 ms | 7.9 ms / 6.8 ms | 24.5 ms / 20.7 ms | 81.5 ms / 68.7 ms | 7.8 ms / 6.7 ms |
| MEB | 4.5 ms / 4.1 ms | 7.2 ms / 8.0 ms | 18.1 ms / 22.9 ms | 57.7 ms / 74.4 ms | 7.2 ms / 7.9 ms |
| PMC | 4.8 ms / 3.6 ms | 10.9 ms / 6.6 ms | 35.4 ms / 18.1 ms | 123.9 ms / 59.5 ms | 10.7 ms / 6.4 ms |
| Peng–Kuo (M0) | 296.7 ms / 63.4 ms | 1.2 s / 311.1 ms | 4.8 s / 1.3 s | 17.9 s / 5.0 s | 1.1 s / 283.7 ms |
| Ours (M3, GPU) | 3.4 s / 3.2 s | 10.5 s / 9.5 s | 40.5 s / 36.4 s | 141.5 s / 126.7 s | 10.1 s / 9.0 s |

# S7. Octree-front context control

Section 4.4 of the paper reports a control in which the geometry predictor reads a different context. Here we give its construction and the full result.

**Construction.** Each neighbor token is one of the $K = 32$ nearest cells of the octree front that the decoder already knows when the cell is coded, instead of the cell's neighbors in the vertex-adjacency graph $G$. When the record of a cell at level $l$ and position $p$ in the coding order is built, that front consists of the level-$l$ cells that are not yet subdivided (records of level $l$ with position greater than $p$) together with the children of the level-$l$ cells already subdivided, which follow from their child patterns. The octree levels are monotonic in our coding order, so this set is available to the decoder at the same moment, and the control is a codec rather than an oracle. Records, targets, context token, network, training recipe and the per-neighbor features (relative position, distance, level difference) are identical to ours; only the neighbor identities change.

**Result.** The control was trained with the Stage-1 recipe of Section 3.4 (from scratch, 30 epochs) and then, unchanged, with the Stage-2 joint budget (2 epochs). Each row of Table S7 is one lineage: the Stage-1 model of that row and the joint model fine-tuned from it. The adjacency row is the Stage-1 and M3 model of the paper. Rates are code lengths under the integer tables of the coder on the 997 logged test meshes, pooled over all 6,920,549 vertices, as in Section 4.4.

To separate the context effect from seed variation, we also trained two further adjacency Stage-1 models from scratch with the recipe used for the control; they reach 7.77 and 7.76 bpv, so the two reseeds differ by 0.014 bpv and the three adjacency Stage-1 models span 0.027 bpv, against 6.82 bpv for the octree front. The gap of 0.96 bpv is therefore more than thirty times the spread of the adjacency models.

We did not integrate the octree-front context into the codec, so these are predictor rates rather than measured file sizes; the connectivity model and the side information are unaffected by the change.

# S8. Integer frequency tables

The codec uses the integer arithmetic coder of Witten, Neal and Cleary (1987) with 16-bit code values. The coder does not take probabilities. It takes an integer frequency $f_s$ per symbol and codes symbol $s$ with $-\log_2(f_s/F)$ bits, where $F = \sum_t f_t$. A predicted probability vector $q$ over $n$ symbols is therefore converted to

$$f_s = 1 + \left\lfloor (16383 - n)\, q_s \big/ \textstyle\sum_t q_t \right\rfloor,$$

and the table is rebuilt for every coded symbol.

**Why 16383.** $16383 = 2^{14} - 1$ is the largest total frequency the coder accepts (`Max_frequency`). Two conditions of the coder fix it. First, after every renormalization the coding interval spans more than $2^{14}$ of the $2^{16}$ code values, so with $F \leq 2^{14} - 1$ every symbol with $f_s \geq 1$ receives a non-empty subinterval. Second, the coder multiplies the interval width ($< 2^{16}$) by a cumulative frequency ($< 2^{14}$), and the product stays below $2^{30}$, within

Table S4: Spurious faces and side information at 12 bits by mesh size.

| Vertices ($n$) | Meshes with $k > 0$ | Median $k$ | Max. $k$ | Median $k/N$ | Side info (bpv, mean) |
|---|---:|---:|---:|---:|---:|
| <1k (345) | 75% | 4 | 850 | 0.74% | 1.47 |
| 1k–5k (329) | 87% | 15 | 1,441 | 0.55% | 0.23 |
| 5k–20k (220) | 89% | 32 | 9,050 | 0.27% | 0.12 |
| >20k (106) | 94% | 94 | 15,323 | 0.20% | 0.10 |
| all (1000) | 84% | 12 | 15,323 | 0.45% | 0.62 |

Table S5: Coding-mode ablation, mean of per-mesh rates (bpv) per stream on the 1,000 test meshes.

| Mode | T | Tuple | P | PivT. | NonP. | Adj. | Total | vs. M0 |
|---|---:|---:|---:|---:|---:|---:|---:|---:|
| M0 | 3.20 | 14.00 | 0.85 | 3.38 | 1.21 | 0.26 | 22.89 | — |
| M1 | 3.20 | 8.41 | 0.85 | 2.61 | 0.74 | 0.26 | 16.07 | −29.8% |
| M1c | 3.14 | 8.95 | 0.82 | 2.61 | 0.74 | 0.17 | 16.42 | −28.3% |
| M2 | 2.67 | 6.25 | 0.92 | 1.71 | 0.92 | 0.16 | 12.63 | −44.8% |
| M2a | 2.83 | 6.13 | 0.81 | 1.71 | 0.92 | 0.16 | 12.57 | −45.1% |
| Oracle | 2.67 | 6.13 | 0.81 | 1.71 | 0.74 | 0.16 | 12.22 | −46.6% |
| M3 | 1.24 | 5.54 | 0.02 | 1.83 | 0.57 | 0.15 | 9.36 | −59.1% |

a signed 32-bit integer. In the terms of the original coder: frequency bits $\leq$ code bits $- 2$ ($14 \leq 16 - 2$), and frequency bits $+$ code bits $\leq$ integer bits ($14 + 16 \leq 31$). As a consequence, the smallest codable probability is about $1/16383 \approx 6.1 \cdot 10^{-5}$ (at most about 14 bits per symbol).

**Why** $1 + \lfloor \cdot \rfloor$ **and** $16383 - n$**.** The added 1 gives every symbol a non-zero frequency. Any symbol therefore remains codable however confident the prediction is, which lossless coding requires. Because $\sum_s \lfloor (16383 - n)\, q_s / \sum_t q_t \rfloor \leq 16383 - n$, reserving $n$ counts for the added ones keeps $F \leq 16383$. The division by $\sum_t q_t$ allows unnormalized input. For example, the Tuple table receives the joint probabilities of the patterns with $T$ occupied children and thereby codes $p(\text{pattern} \mid T)$.

**Cost.** The conversion changes the code length in two ways. The added ones take $n - 1$ counts away from the likely symbols, and the floor discards less than one count per symbol. Both effects grow with $n$. For a confident prediction the expected excess approaches $(n - 1)/((16383 - n) \ln 2)$ bits per symbol: $6 \cdot 10^{-4}$ bits for $n = 8$ and 0.023 bits for $n = 255$. On the 997 logged test meshes, M3 with integer tables is within 0.01% of the ideal code length $-\log_2 q_s$: 6.0721 vs. 6.0719 bpv for geometry (T and Tuple, $n \leq 70$) and 2.3539 vs. 2.3540 bpv for connectivity. The connectivity value is evaluated with one three-symbol table per neighbor; the codec codes the same decision as two binary tables, which has the same ideal length. Coding the geometry pattern with one 255-symbol table instead of T and Tuple has the same ideal length, $-\log_2 p(T) - \log_2 p(\text{pattern} \mid T) = -\log_2 p(\text{pattern})$, but costs 6.1277 bpv (+0.9%). This is why the codec writes T and then Tuple.

## S9. Device dependence

A bitstream can be decoded only on the type of device that encoded it (Section 5.1 of the paper). We encoded six meshes on four GPU models and three CPUs. Repeated encoding on one device gave identical streams, but the bytes differed between devices in every case except the two Intel CPUs, including between two GPUs of the same architecture, while the stream sizes agreed to within one byte. With the device check disabled, decoding on a different GPU lost synchronization at the fifth octree level.

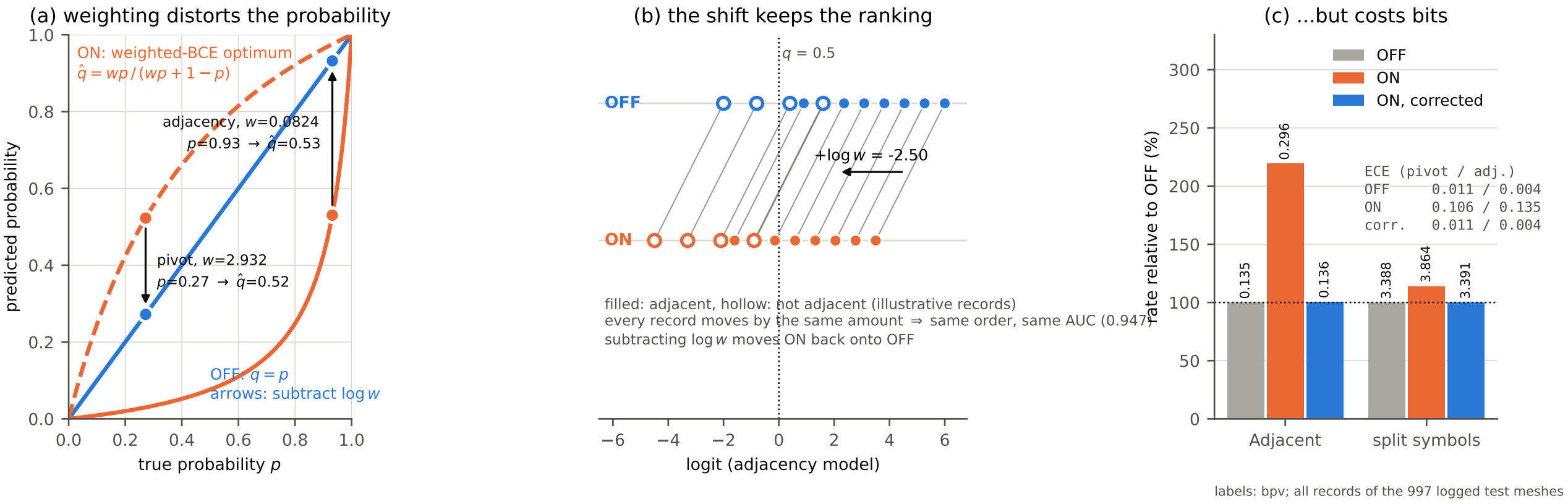


Figure S2: Class weighting on the connectivity model. (a) Optimum of the weighted binary cross-entropy (orange) against the calibrated prediction (blue); arrows: subtracting $\log w$. (b) Logits of illustrative adjacency records before (OFF) and after (ON) weighting; filled: adjacent, hollow: not adjacent. (c) Rate relative to OFF on all connectivity records of the 997 logged test meshes; labels give bpv (Table 3 of the paper).

Table S6: Configuration of the predictors, training and evaluation.

| | |
|---|---|
| Backbone | 6 post-norm Transformer encoder layers, $d_{\text{model}} = 256$, 8 heads, feed-forward 1024 with ReLU, dropout 0.1; linear input embedding; learned positional table initialized at scale 0.02; layer normalization after embedding + position; padded slots masked. About 4.8 M parameters per predictor (backbone and independent heads). |
| Embedding normalization | Removing the layer normalization after embedding + position raises the connectivity rate by 0.2% and 0.3% for two seeds; both variants stay well calibrated (ECE 0.004–0.008). It was not ablated for geometry. In early experiments at learning rate $10^{-3}$ the predictions collapsed to constants; lowering the learning rate to $10^{-4}$ prevented this, the normalization alone did not. |
| Inputs | Geometry: context token 5-d, neighbor tokens 7-d, up to 32 neighbors (0.01% of the cells have more; 0.02% of the neighbor tokens are dropped). Connectivity: context 10-d, neighbors 11-d, up to 28 (0.005% of the splits have more and are coded with M0). |
| Independent heads | MLP $256 \rightarrow 128 \rightarrow$ output with ReLU and dropout 0.1: 8 child logits (geometry); per-neighbor pivot and assignment logits and one adjacency logit (connectivity). |
| Joint geometry head | $g$: MLP $256 \rightarrow 512 \rightarrow 512 \rightarrow 255$ with GELU, last layer zero-initialized. |
| Joint connectivity head | Causal pre-norm Transformer, 2 layers, width 128, 4 heads, feed-forward 512, no dropout; input $(h_j, s_{j-1})$; output layer (3 logits) zero-initialized. |
| Stage 1 | From scratch, plain binary cross-entropy (sum over the per-child or per-neighbor outputs and the adjacency), AdamW (weight decay $10^{-4}$), constant learning rate $10^{-4}$, gradient clipping 1.0, bf16, 8 RTX A5000 GPUs, effective batch 2,048, up to 80 epochs; checkpoint with the lowest validation bit count. Geometry training at this learning rate is prone to late divergence: the run used (best epoch 14) diverged at epoch 15, two further runs with other seeds diverged at epochs 18 and 26, and their best validation rates differ by 0.4%. |
| Stage 2 | Joint heads on the Stage-1 weights; geometry: cross-entropy of the 255-way pattern; connectivity: summed three-class cross-entropy of the split symbols plus binary cross-entropy of Adjacent; 2 epochs, peak learning rate $10^{-4}$ (backbone) and $3 \cdot 10^{-4}$ (new modules), 500 warm-up steps, cosine decay to one tenth. |
| Records | One geometry record per cell subdivision, one connectivity record per vertex split, logged exhaustively by the codec: 154.7 M / 36.5 M records from 6,968 training meshes. The logs of 32 training and 3 test meshes are missing (the logging process was killed by the system, reached a one-hour limit, or wrote an unreadable file), so offline evaluations use 997 test meshes (the 3 test meshes have 29,316 to 43,798 vertices). |
| Losslessness | Every decoded mesh is compared with the quantized mesh as a set of grid points and a set of non-degenerate triangles, each triangle taken as an unordered triple of grid points, so face orientation and repeated faces are not compared. All codecs passed at every bit depth (6 to 12) on all 1,000 test meshes, except one PMC decode of a merged mesh, for which the file of the original mesh, which passed, is used. |
| Near-duplicates | The split was made per mesh, so we searched for near-duplicates (D2 shape distributions, then the Chamfer distance after PCA alignment): 76 test meshes have a near-identical training or validation mesh. Excluding them gives a mean rate including side information of 9.89 instead of 9.98 bpv, and 9.28 against 9.05 bpv for PMC above 20,000 vertices. |
| Seeds | Repeated Stage-2 runs from the same Stage-1 model (three for connectivity, two for geometry) differ by at most 0.002 bpv. Two further connectivity pipelines, each trained from scratch and then fine-tuned jointly, give 2.34 and 2.35 bpv, so all five joint runs lie within 0.011 bpv (0.5%), and the same-budget independent control on one of them again gains less than 1% (0.7%). |
| ECE | 15 equal-width bins over the predicted probability of the positive class. |
| Integer tables | $f_s = 1 + \lfloor (16383 - n)\, q_s / \sum_t q_t \rfloor$, rebuilt for every symbol (Section S8). |
| Metro | PyMeshLab, symmetric, $\min(10^6, \max(10^5, 10V))$ samples, relative to the bounding-box diagonal. |
| BD-rate | Cubic fit of $\log_{10}$ rate over quality ($-20 \log_{10}$ Metro RMS or PSNR), integrated over the overlapping quality range; 10–12-bit variant: piecewise linear over the three points. |
| Baselines | Draco 1.5.7, mesh mode, cl 10, `-qp 12`; MPEG Edgebreaker (V-DMC TM `ebEncode`, `-qp 12 -intAttr -unify=false`); AOMedia PMC v18.0b, `T0DefaultL4` configuration, `-gbits=12 -mode=0 -lossless=1`. |

Table S7: Geometry rate in bpv with the two contexts, before and after joint training. “Stage 1” is the model with independent heads and no joint heads; it is not the same as the same-budget independent control of Section 4.4, which reaches 7.71 bpv after a Stage-2 budget. The two effects are independent: the joint gain is the same on either context, and the context gain is the same at either stage.

| Context | Stage 1 | Joint (M3) | Joint gain |
|---|---|---|---|
| Mesh adjacency (ours) | 7.78 | 6.07 | $-22.0\%$ |
| Octree front ($K = 32$) | 6.82 | 5.32 | $-22.1\%$ |
| Context gain | $-12.4\%$ | $-12.5\%$ | |


\end{document}